\pdfoutput=1
\PassOptionsToPackage{unicode}{hyperref}
\PassOptionsToPackage{hyphens}{url}
\PassOptionsToPackage{dvipsnames,svgnames,x11names}{xcolor}
\documentclass[
  11pt,
  letterpaper]{article}
\usepackage{amsmath,amssymb}
\usepackage{iftex}
\usepackage[T1]{fontenc}
\usepackage[utf8]{inputenc}
\usepackage{textcomp} 
\usepackage{lmodern}
\IfFileExists{upquote.sty}{\usepackage{upquote}}{}
\IfFileExists{microtype.sty}{
  \usepackage[]{microtype}
  \UseMicrotypeSet[protrusion]{basicmath} 
}{}
\makeatletter
\@ifundefined{KOMAClassName}{
  \IfFileExists{parskip.sty}{%
    \usepackage{parskip}
  }{
    \setlength{\parindent}{0pt}
    \setlength{\parskip}{6pt plus 2pt minus 1pt}}
}{
  \KOMAoptions{parskip=half}}
\makeatother
\usepackage{xcolor}
\usepackage[margin=1in]{geometry}
\usepackage{longtable,booktabs,array}
\usepackage{calc} 
\usepackage{etoolbox}
\makeatletter
\patchcmd\longtable{\par}{\if@noskipsec\mbox{}\fi\par}{}{}
\makeatother
\IfFileExists{footnotehyper.sty}{\usepackage{footnotehyper}}{\usepackage{footnote}}
\makesavenoteenv{longtable}
\usepackage{graphicx}
\makeatletter
\def\maxwidth{\ifdim\Gin@nat@width>\linewidth\linewidth\else\Gin@nat@width\fi}
\def\maxheight{\ifdim\Gin@nat@height>\textheight\textheight\else\Gin@nat@height\fi}
\makeatother
\setkeys{Gin}{width=\maxwidth,height=\maxheight,keepaspectratio}
\makeatletter
\def\fps@figure{htbp}
\makeatother
\providecommand{\tightlist}{%
  \setlength{\itemsep}{0pt}\setlength{\parskip}{0pt}}
\usepackage{mathptmx}
\usepackage{microtype}
\usepackage{needspace}
\usepackage{float}
\usepackage{caption}
\usepackage{amsmath, amssymb}
\ifLuaTeX
  \usepackage{selnolig}  
\fi
\IfFileExists{bookmark.sty}{\usepackage{bookmark}}{\usepackage{hyperref}}
\IfFileExists{xurl.sty}{\usepackage{xurl}}{} 
\hypersetup{
  pdftitle={Credit Without Context: Rethinking Execution Accuracy in Retrieval-Augmented Text-to-SQL},
  pdfauthor={Arjun Rao; Nishant Gopinath},
  colorlinks=true,
  linkcolor={black},
  filecolor={Maroon},
  citecolor={Blue},
  urlcolor={blue},
  pdfcreator={LaTeX via pandoc}}

\title{Credit Without Context: Rethinking Execution Accuracy in
Retrieval-Augmented Text-to-SQL}
\author{Arjun Rao\\ arjun.rao01@sap.com \and Nishant Gopinath\\ nishant.gopinath@sap.com}
\date{December 2026}

\begin{document}
\maketitle
\begin{abstract}
Retrievers, table budgets and generators for text-to-SQL are compared on
public benchmarks by execution match (EX): does the query return the
reference rows? We show that public-benchmark EX can overestimate
performance when the model cannot rely on familiar table names and key
values, mainly when retrieval is incomplete. On a copy of BIRD with
opaque database and table names and remapped identifier keys, the model
writes new queries from the same retrieved tables. Public EX overstates
the copy's execution match by 10.0 points for Claude Sonnet 5.5 and 2.9
for GPT-5.4 (all conditions), and by 40.0 and 14.0 points on incomplete
top-5 retrievals. Much of the excess comes from queries that read
unshown tables or use original identifier values. We propose
\textbf{GEX} (grounded execution match), computed from saved SQL, which
keeps a match if the query reads only shown or evidence-named tables,
still matches when identifier keys are scrambled, and passes a literal
check on natural keys. For both models, GEX on BIRD is within about 1
point of the copy and agrees with it case by case at kappa 0.90 and 0.85
(EX 0.71 and 0.78), partly by construction. Across three retrieval
changes per model, GEX estimates effects on the copy with a mean
absolute error of 1.2 points versus 4.9 for EX; it is closer in five of
six, and overstates the reranker's cost for Sonnet (7.9 points; 4.7 on
the copy). On an audit sample drawn before GEX was refined, a
three-family LLM-judge panel finds initial GEX credit deserved 92.3\% of
the time, versus 82.2\% for EX (+10.1, question bootstrap {[}5.8,
16.1{]}), partly by construction. For teams' own systems, we propose
\textbf{GDM} (grounded data match): GEX's grounding gate over a lenient
data match, reporting the ungrounded share as a deployment risk. Later
metric versions and their pass criteria were fixed before scoring; GDM
failed its first test and passed a second, declared afterwards.

\end{abstract}

\hypertarget{introduction}{%
\needspace{8\baselineskip}
\section{1 Introduction}\label{introduction}}

A large warehouse schema can exceed what fits usefully in a prompt, so a
retriever picks a few tables, and a generator writes the query.
Retrievers, budgets and generators are compared on public benchmarks
such as BIRD (Li et~al., 2023) and scored by execution match (EX): the
generated query returns the same rows as the reference. The comparison
assumes that a matching answer was built from what the system showed the
model. On a public benchmark, that assumption can fail. A strong model
can reference a table the retriever never supplied, because it has seen
the schema or can infer a table name from the question, evidence or
column names, and it can filter on an ID such as
\texttt{district\_id~=~1} that appears nowhere in the prompt. EX
credits both. On a company's own schema, neither can come from memory of
a public benchmark, unless the schema is itself widely published, as
with standard enterprise resource planning (ERP) tables.

Teams often validate the system they choose on their own curated test
sets. Still, they make earlier decisions on the public benchmark: which
configuration to ship, which retrieval metric to monitor, and how well
to expect the system to perform. We show that EX can distort estimates
of retrieval improvements and of expected performance when table names
carry no meaning the model can recall and identifier values are
remapped, as on a transformed copy of the benchmark. We also show that
the choice between EX and a grounded score changes how well retrieval
metrics appear to predict downstream success. We propose grounding-aware
scores that reduce these distortions.

\textbf{Contributions.}

\begin{enumerate}
\def\labelenumi{\arabic{enumi}.}
\tightlist
\item
  \textbf{Evidence that EX credits unsupplied context} (Section 5). On
  incomplete top-5 retrievals of the 400-question set, Claude Sonnet 5.5
  (Sonnet below) writes 336 unshown table names, and 322 of them (96\%)
  name a reference table missing from the prompt; Shen (2026) reports a
  similar pattern on BIRD for another model (Section 8). Scrambling
  identifier keys removes further matches, including queries with
  hard-coded IDs the prompt never gave. On the BEAVER enterprise
  warehouse we did not observe the same model reading an unshown table,
  though accuracy is low for every model we ran there (Appendix B).
\item
  \textbf{GEX}, a grounded execution match computed from saved outputs
  (Section 3).
\item
  \textbf{A transfer test for evaluation metrics} (Sections 4 and 5):
  build a transformed copy with opaque database and table names and
  remapped identifier keys, which removes the semantic cues in the
  original names and the original ID values, show the same retrieved
  tables, and ask which public score predicts the copy's. GEX predicts
  the copy's execution match within about 1 point for both frontier
  models (Sonnet and GPT-5.4), compared with 10.0 and 2.9 points for EX,
  and estimates the size of retrieval effects more closely (mean
  absolute error 1.2 versus 4.9 points over six descriptive
  comparisons). Part of this agreement is built in, because GEX's checks
  mirror the copy's changes, and the copy reuses the identifier mapping
  of one of the four scrambled databases that GEX's check 3 uses
  (Section 4); dropping that database changes none of the 8,575 case
  verdicts (Section 5.2). The copy's verdicts, however, come from new
  generations, and fresh SQL on the copy matches the reference in only
  10 of the 181 Sonnet cases that GEX removes (5 of 68 for GPT-5.4). On
  an audit drawn before GEX was refined, an LLM-judge panel finds GEX's
  credit deserved more often than EX's (Section 6).
\item
  \textbf{GDM}, grounded data match, for teams scoring their own systems
  (Section 7): GEX's checks as a gate over a lenient data match, with
  ``right but ungrounded'' reported as a separate risk number. Its first
  declared test failed one criterion, and the declared consequence of
  that failure was to keep GEX; a second test, declared after that
  result, checked the answers GDM adds and passed. GDM predicts lenient
  data match on the copy within 1 point; a fitted weighting does no
  better than the gate, and on 39 decided fresh cases that only GDM
  credits, the panel calls 37 grounded.
\end{enumerate}

GEX versions 2 and 3 (Appendix A) and both rounds of GDM testing were
declared with their pass criteria and committed before scoring; version
1's criteria were recorded with its first results. Each version was
tested on the transformed copy and on fresh cases not used to design it.
The copy itself was revised twice during development: once to make table
names unique and once, with version 2, to remap only identifier keys as
the metric does. The final transfer result is therefore not independent
of the development process, but version 1's gap to the copy, before any
change to its grounding checks, was already small (\textminus{}0.8 points for
Sonnet and \textminus{}1.3 for GPT-5.4, measured after the copy's table names were
made unique and the database-prefix rule was added to check 1; Sonnet's
gap was \textminus{}0.2 before that fix; Appendix A). Version 1 passed against a
copy that shared its flaw of scrambling years, which the audit, not the
transfer test, exposed: agreement with the copy is necessary but not
sufficient evidence that a metric is valid. Where a version was refined
from audit cases, its audit numbers are reported as consistency checks
only (Appendix A).

\hypertarget{the-problem-what-execution-match-credits-when-retrieval-misses}{%
\section{2 The problem: what execution match credits when retrieval
misses}\label{the-problem-what-execution-match-credits-when-retrieval-misses}}

\textbf{Terms.} The \emph{reference tables} of a question are the tables
its reference (gold) query reads. BIRD's \emph{evidence} is a short
external-knowledge note given with each question. An answer is
\emph{grounded} when it relies only on tables and values the prompt
supplied. A retrieval at budget K is \emph{complete} when every
reference table is in the top K. \emph{Execution match} (EX) is BIRD's
rule, reported there as execution accuracy: same set of rows as the
reference query on the same database. Our implementation rounds
floating-point values to six decimals, decodes byte strings and fetches
at most 100,001 rows, so it is close to, but not identical with, BIRD's
official evaluator. A \emph{case} is one question, one retrieval
condition, one generator.

\textbf{Three ways to match without being grounded.} Given an incomplete
set of tables, a generator can still match using a table or value that
the prompt did not explicitly supply, in three ways. The first two can
fail when familiar table names and identifier values are unavailable.
The third can still match then, but it uses knowledge from outside the
prompt:

\begin{itemize}
\tightlist
\item
  \textbf{Unshown tables.} It references a table that was not supplied
  in the prompt, recalling its name from the benchmark or inferring it
  from the available context.
\item
  \textbf{Remembered identifier values.} It filters on a surrogate key,
  such as \texttt{publisher\_id~=~13} for ``Marvel Comics'', instead
  of joining the lookup table that was not shown.
\item
  \textbf{Values nobody gave.} It compares a natural key with a value
  from outside the prompt, such as a zip-code range for ``Maryland''.
\end{itemize}

None of these is a retrieval success, yet EX credits all three. It also
credits them unevenly: the effect varies substantially across
generators, perhaps because of differences in benchmark familiarity,
inference capability or reasoning settings. The uneven credit changes
the size of differences between generators, retrievers and budgets.

\textbf{What an offline score must do.} A desirable property of a public
evaluation score is that it predicts system performance when familiar
schema identifiers and database-specific values are unavailable. We use
this as a test of metric validity: given the same retrieved tables, how
closely does the public score predict performance on a transformed copy
of the benchmark, both in aggregate and case by case?

\hypertarget{gex-grounded-execution-match}{%
\needspace{8\baselineskip}
\section{3 GEX: grounded execution
match}\label{gex-grounded-execution-match}}

A case earns GEX credit only if it passes four checks. The first is
execution match; the others remove the three kinds of ungrounded credit.

\begin{enumerate}
\def\labelenumi{\arabic{enumi}.}
\tightlist
\item
  \textbf{Match.} The query matches the reference on the benchmark
  database (BIRD's set rule). A \texttt{database.table} prefix naming
  the question's own database is accepted as a formatting slip. This
  normalization is applied identically when computing EX and GEX.
\item
  \textbf{Shown tables only.} Every base table the query reads (parsed
  with sqlglot) was shown in the prompt from the question's database, or
  is named in the evidence as \texttt{table.column}. Because the
  evidence is benchmark input, such a table counts as shown in full. As
  coded, the rule matches a table name followed by a period (spaces
  allowed around it) and any word, so a table name that ends a sentence
  also counts; no credited answer in our runs relies on that reading.
  This is a table-level refinement of the database-level lineage check
  of Shen (2026; Section 8). Here every query runs on the question's own
  database, where another database's table exists only if it shares a
  name, so a database-level check adds little beyond EX; the gain comes
  from checking what was shown.
\item
  \textbf{Identifier keys scrambled.} On copies of the database, every
  identifier key group gets new values. A key group is a primary key and
  every foreign key referencing it (from BIRD's schema file). We
  consider only key columns tagged integer, number or int in the schema
  file. A key group is an \emph{integer key group} if it holds at least
  one non-NULL value and every non-NULL value is stored as an integer,
  and an \emph{identifier key group} if, in addition, one of its column
  names ends in ``id'', ignoring case. Only identifier key groups are
  scrambled; NULLs keep their value. Joins on those keys still pair the
  same records, though projected ID values change with the mapping. The
  query and the reference are rerun on each copy and must still match.
  We make four copies: three with random mappings and one with an
  order-preserving mapping. A case must match on all four. The
  order-preserving copy keeps the order of IDs within each key group,
  but the relative order of values from different groups can change, and
  so can the result of a query with an unresolved tie. A match kept
  there but lost on a random copy is consistent with dependence on order
  within a group.
\item
  \textbf{Natural keys given.} We call the remaining integer key groups
  natural keys (in BIRD dev: years, lap and pit-stop numbers, zip
  codes). They keep their values, because they mean something outside
  the database. Instead, every integer (or all-digit string) literal
  that is itself an operand of a comparison (=, !=,
  \textless\textgreater, IN, \textless, \textless=, \textgreater,
  \textgreater=, or BETWEEN) involving a natural-key column (literals
  inside arithmetic, casts or functions are not read) must appear in the
  question or evidence. The check is a syntax-tree heuristic: it tests
  every comparison whose subtree contains a natural-key column,
  including aggregates (as in \texttt{COUNT(year)~=~2}) and
  subqueries. On the SQL side, an unquoted signed literal such as
  \texttt{-7} is not checked (it parses as a negation), while a quoted
  \texttt{\textquotesingle{}\textminus{}7\textquotesingle{}} is checked like any
  other literal. On the prompt side, numbers are read from the question
  and evidence as unsigned digit runs that are not part of a decimal or
  dotted number, with any comma between a digit and three further digits
  removed, so 1,000 reads as 1000 but an unspaced list such as 1990,1991
  reads as one number (a given \textminus{}7 licenses 7; 1.5, 15.03.1995 and a
  number written as a word license nothing). Columns are matched by name
  within the question's database. A value \(n\) also passes if \(n-1\)
  or \(n+1\) appears, so a range bound such as
  \texttt{year\ \textgreater{}\ 1994} for ``from 1995'' passes. The
  values 0 and 1 are always allowed, and a comparison is skipped when
  any string literal in it contains a date-part directive (\texttt{\%m},
  \texttt{\%d}, \texttt{\%H}, \texttt{\%M}, \texttt{\%S}, \texttt{\%j}
  or \texttt{\%w}).
\end{enumerate}

Formally:

\[
\begin{aligned}
\mathrm{GEX}(c) = {} & \mathrm{match}(q, r, D) \;\wedge\; \big(\mathrm{tables}(q) \subseteq \mathrm{shown}(c) \cup \mathrm{ev}(c)\big) \\
& \wedge\; \big(\forall D' \in \mathrm{copies}(D):\ \mathrm{match}(q, r, D')\big) \;\wedge\; \big(\mathrm{nat}(q) \subseteq \mathrm{given}(c)\big)
\end{aligned}
\]

Here \(q\) is the generated query, \(r\) the reference and \(D\) the
benchmark database. The sets \(\mathrm{tables}(q)\),
\(\mathrm{shown}(c)\) and \(\mathrm{ev}(c)\) hold the base tables \(q\)
reads, the tables shown in the prompt and those named in the evidence;
\(\mathrm{copies}(D)\) holds the four scrambled copies. The set
\(\mathrm{nat}(q)\) holds the literals, other than 0 and 1, that check 4
reads in comparisons involving natural-key columns (comparisons
containing a date-part directive are skipped), and \(\mathrm{given}(c)\)
holds each number \(n\) read from the question or evidence as check 4
describes, with \(n - 1\) and \(n + 1\).

\textbf{Design choices.} GEX keeps execution match as its base, so it
never credits more than EX; it only removes credit. It scrambles keys
rather than asking a model or a person whether an ID was given, because
scrambling tests what matters for deployment: whether the answer depends
on the original values, without judging intent. It does not scramble
natural keys, because scrambling a year destroys the question's meaning
(a correct \texttt{year~BETWEEN~1990~AND~2000} would fail); instead,
it checks whether the question or evidence supports those values. Key
groups come from the primary and foreign keys in BIRD's schema file,
joined by union-find, and integrity checks confirm that row counts and
join counts are unchanged on every copy. Questions whose reference
compares a key with an integer literal, whose question or evidence gives
an ID, whose reference changes row count under any of the four mappings,
or whose reference depends on key order are left out of the scrambling
set (Section 4). We applied this exclusion to the GEX, GDM, transfer and
audit analyses; the automatic screen missed one such question, financial
108 (question 108 of the financial database), which remains in the
reported cohort (Appendix D); dropping it moves neither the
all-condition nor the incomplete top-5 gaps in Table 2 by more than 0.3
points and leaves the six-effect errors of Section 5.3 at 4.9 (EX) and
1.2 (GEX). Figures that name the 400-question set (in Section 5.1, and
the repeat-generation and prompt figures in Section 4) include the 57
questions outside the 343-question cohort. Other evaluations can score
the excluded questions with checks 1, 2 and 4 only, that is, with the
copies(D) term left out. Check 3 scrambles integer identifier key groups
only; text identifiers (such as \texttt{uuid} or \texttt{CDSCode}) keep
their values. Check 4 is a grounding rule rather than a transfer rule:
natural keys keep their values on the transformed copy too, so an answer
that uses a remembered zip range can still match there. Check 4
therefore requires such values to come from the prompt; in our runs it
removes credit in 3 cases. It is lightly exercised here, because the
343-question cohort leaves out the 15 questions that pass the
identifier-only screen but failed version 1's screen over all integer
keys (Section 4). Queries that sqlglot cannot parse are treated as
reading no unshown table; on a re-parse with sqlglot 25.20.2, 45 of the
8,575 saved queries do not parse, and none of them matches the
reference, so under that version the rule affects no credited answer
(the experiment's own sqlglot version was not recorded). The extractor
drops common-table-expression (CTE) names before checking, so a CTE
named like a base table could hide a read of that table; no saved query
defines such a CTE.

\textbf{Cost.} GEX needs the saved generated and reference SQL, the
tables shown to the generator, the question and evidence, the databases
and a SQL parser; it makes no model calls. In our version 1 run,
building four scrambled copies of BIRD dev and rerunning about 5,300
distinct queries on each took under 20 minutes on one cloud CPU.
Appendix D describes a standalone scorer and its agreement with the
experiment.

\textbf{What GEX measures.} GEX is not intended to replace execution
match as a measure of end-to-end task performance. It measures execution
success under grounding constraints on the information available to the
generator. Recovering omitted schema information through prior knowledge
or inference may be a useful model capability, but attributing such
success to retrieval distorts comparisons between retrieval
configurations.

\hypertarget{setup}{%
\section{4 Setup}\label{setup}}

\textbf{Data.} We downloaded BIRD dev (Li et~al., 2023), the
\texttt{dev.zip} release on the BIRD site, in November 2026: 1,534
questions over 11 SQLite databases. We pooled their 75 tables into one
catalog, so the retriever is not told the question's database. BIRD's
evidence text is in every prompt. Cross-model results use a fixed
400-question subset (seed 0). The final scrambling rules keep 358 of
these. The 42 left out are questions whose reference compares a key with
an integer literal, whose question or evidence gives an ID, whose
reference changes row count under any of the four mappings, or whose
reference depends on key order. No result below uses this 358-question
set directly. Every comparison of GEX versions uses the 343 questions
kept by all versions (15 more were left out by version 1's rules, which
also scrambled natural keys), so versions are compared on the same
cases. Unless a result names the 400-question set, it uses these 343
questions.

\textbf{Retrievers and conditions.} BM25; a hybrid of BM25,
Qwen3-Embedding-0.6B (Zhang et~al., 2025c) and bge-large-en-v1.5 (Xiao
et~al., 2024) fused by reciprocal rank (Cormack et~al., 2009); and the
hybrid reranked by bge-reranker-v2-m3 over its top 30. Retrievers see
the question only; the evidence is added to the prompt after retrieval.
Five conditions per question: each retriever's top 5 (BM25@5, hybrid@5,
reranked@5), the hybrid's top 15 (hybrid@15), and the reference tables
alone (a control with perfect retrieval).

\textbf{Generators.} Three open-weight models were served with vLLM
(Kwon et~al., 2023) at temperature 0: Qwen2.5-Coder-14B-Instruct and
-32B-Instruct (Qwen 14B and Qwen 32B below; Hui et~al., 2024) and
OpenAI's gpt-oss-120b (OpenAI, 2025) at low reasoning effort. Two API
models were run in November 2026: Sonnet, with no thinking or effort
setting sent (the API's defaults, which Anthropic documents as adaptive
thinking at high effort), and GPT-5.4 with low reasoning effort
requested. The two frontier models therefore did not run at matched
reasoning effort. Generation allowed up to 1,024 output tokens for the
Qwen models, 4,096 for gpt-oss-120b and 2,048 for Sonnet; no limit was
set for GPT-5.4. One prompt format for all: each shown table's name,
columns and types, with no foreign-key declarations and no sample
values, so a missing table's name cannot appear in the prompt through a
foreign key. Each table is preceded by a header line naming its database
(D01 to D11 on the copy), and the instruction says all tables come from
one database, which is false whenever retrieval mixes databases (81 to
100\% of retrieved prompts on the 400-question set, by condition). Our
client asked the API models for temperature 0 and resent a request
without it when the API refused; the Sonnet API rejected it, and the
GPT-5.4 API rejected it at the low reasoning effort we requested, so
both frontier models ran at default sampling. A replay of the GPT-5.4
path on 6 December 2026 dropped only the temperature and ran at low
reasoning effort, which is consistent with the November runs having used
the requested settings. Generation is therefore not deterministic:
repeating the same Sonnet prompts at hybrid@5 gave identical SQL for
51.5\% of questions and changed the execution-match verdict for 22 of
400 (5.5\%), so sampling variability can contribute to case-level
disagreement with the copy; we did not estimate its contribution there.

\textbf{The transformed copy.} To test transfer, we build a copy of BIRD
whose table names and ID values a model cannot have seen. Every table
gets an opaque, globally unique name (T001 to T075) and every database a
label (D01 to D11). Identifier keys are remapped with the same mapping
as the first of check 3's random copies; natural keys and column names
stay, as in a real schema. The copy was revised alongside the metric:
its remapping was narrowed to identifier keys when GEX version 2 stopped
scrambling natural keys (Appendix A). The reference SQL and qualified
\texttt{table.column} mentions in the evidence are rewritten to the new
names; table names elsewhere in the question or evidence are not. For
each case, we show exactly the tables the public run showed, under their
new names, generate a new query, and score it on the copy. The generator
has the same information as in the public run, minus BIRD's database
names, its table names (in the schema and in qualified evidence
mentions) and its identifier-key values. Opaque names also remove cues
that a model new to BIRD could use: a column \texttt{publisher\_id} no
longer points to a table called \texttt{publisher}. On the copy, a
remembered table name, a remembered value of a remapped identifier key
or a table name guessed from a column name no longer points to the right
data, though a correct guess or a coincidental match remains possible.
Column names, questions, data and other values remain as in BIRD. The
gap between public EX and the copy measures the joint effect of opaque
database and table names and remapped identifier keys on this BIRD copy;
it is not an estimate for a private schema, where descriptive names
would help but unfamiliar questions and data would not. Figure 1
summarizes the design.

\begin{figure}[H]
\centering
\includegraphics[width=1\textwidth,height=\textheight]{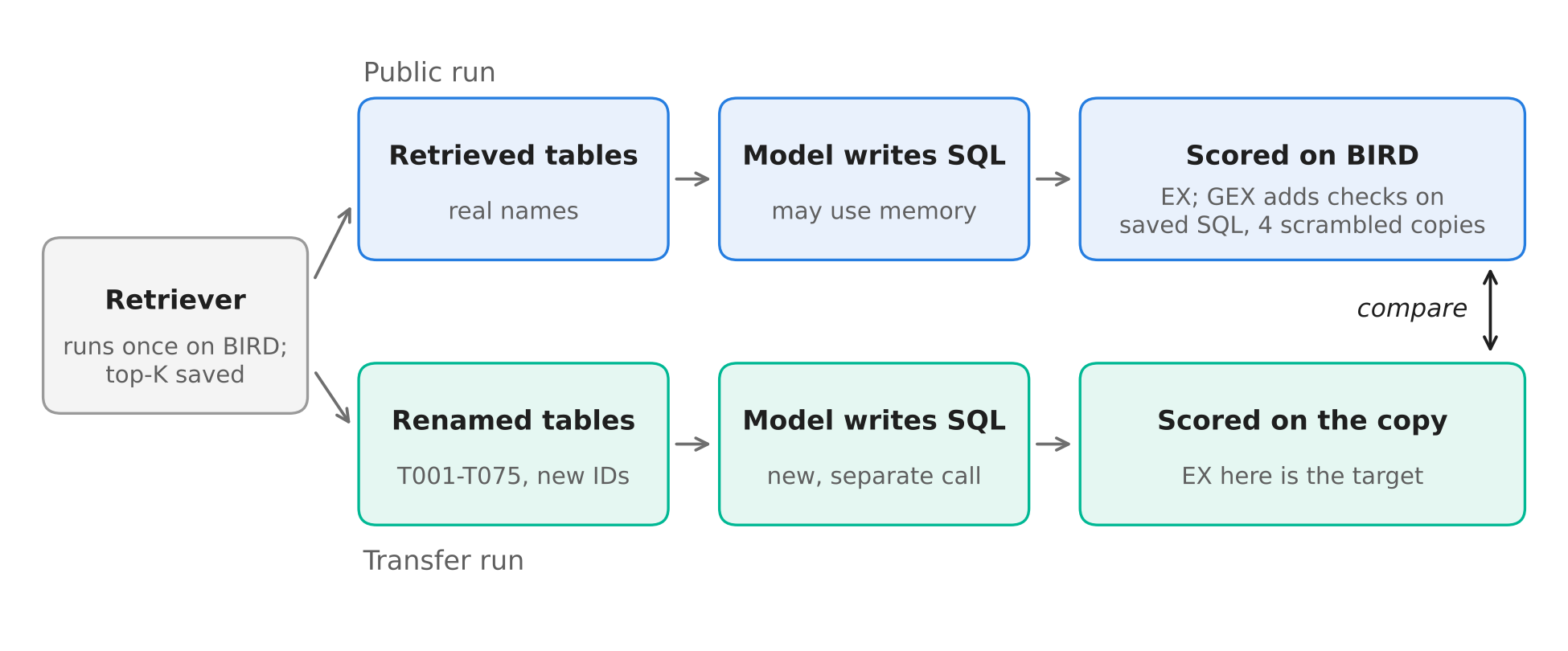}
\caption{Figure 1. The transfer test. The retriever runs once and its
tables are saved. The public run shows the model those tables under
their real names; the transfer run shows the same tables renamed, with
identifier keys remapped, and asks the model for a new query. A public
score is judged by how well it predicts execution match on the copy.}
\end{figure}

\textbf{Statistics.} Transfer intervals are 95\% bootstrap intervals
over questions (4,000 draws), since a question contributes several
cases. Audit intervals resample the cases the judge panel decided,
within sampling strata, and for the main paired comparisons also whole
questions (Section 6); the AUC intervals of Section 5.4 use 1,000 draws.
Case agreement is Cohen's kappa. For GEX versions 2 and 3 and for GDM,
the pass criteria were committed before that version was scored on the
copy. The same authors wrote them, minutes to hours before scoring, with
the copy's generations already in hand; the declarations therefore guard
against changing a criterion after seeing its result, not against
criteria shaped by earlier results. Version 1's criteria were recorded
with its first results (Appendix A).

\hypertarget{results}{%
\section{5 Results}\label{results}}

\hypertarget{execution-match-over-credits-where-retrieval-failed}{%
\subsection{5.1 Execution match over-credits where retrieval
failed}\label{execution-match-over-credits-where-retrieval-failed}}

Table 1 and Figure 2 give match rates on incomplete top-5 retrievals,
where at least one reference table is missing. The open models match 7.6
to 11.0\% of the time; Sonnet matches 49.0\%, and GPT-5.4 21.3\%. When
the two frontier models write new queries for the same cases on the
transformed copy, they match 9.1\% and 7.4\% of the time (Table 1),
close to GEX's 7.8\% and 5.9\%. On the 400-question set, with no
reference table shown at all (106 cases), Sonnet still matches 46.2\% of
cases, compared with 0 to 1.9\% for the open models (scored before the
database-prefix rule, which does not affect Sonnet). GEX can be above
zero on incomplete retrievals because a missing reference table may be
named in the evidence (which counts as shown) or be avoidable by a valid
alternative query.

\par\noindent\begin{minipage}{\linewidth}
\textbf{Table 1.} Match rate (\%) on BIRD for incomplete top-5
retrievals (at least one reference table missing), three retrievers
pooled: 408 cases per model from 343 questions. Shown tables only is EX
plus GEX's shown-tables check. The last row regenerates the same cases
on the transformed copy (frontier models only).\par\medskip
\noindent\begin{tabular}{@{}llllll@{}}
\toprule\noalign{}
& Qwen 14B & Qwen 32B & gpt-oss-120b & Sonnet & GPT-5.4 \\
\midrule\noalign{}
EX & 10.0 & 11.0 & 7.6 & 49.0 & 21.3 \\
Shown tables only & 5.6 & 5.4 & 5.4 & 15.4 & 10.0 \\
GEX & 5.6 & 4.7 & 3.4 & 7.8 & 5.9 \\
EX on the transformed copy & not run & not run & not run & 9.1 & 7.4 \\
\bottomrule\noalign{}
\end{tabular}
\end{minipage}\par\medskip

\begin{figure}[H]
\centering
\includegraphics[width=0.9\textwidth,height=\textheight]{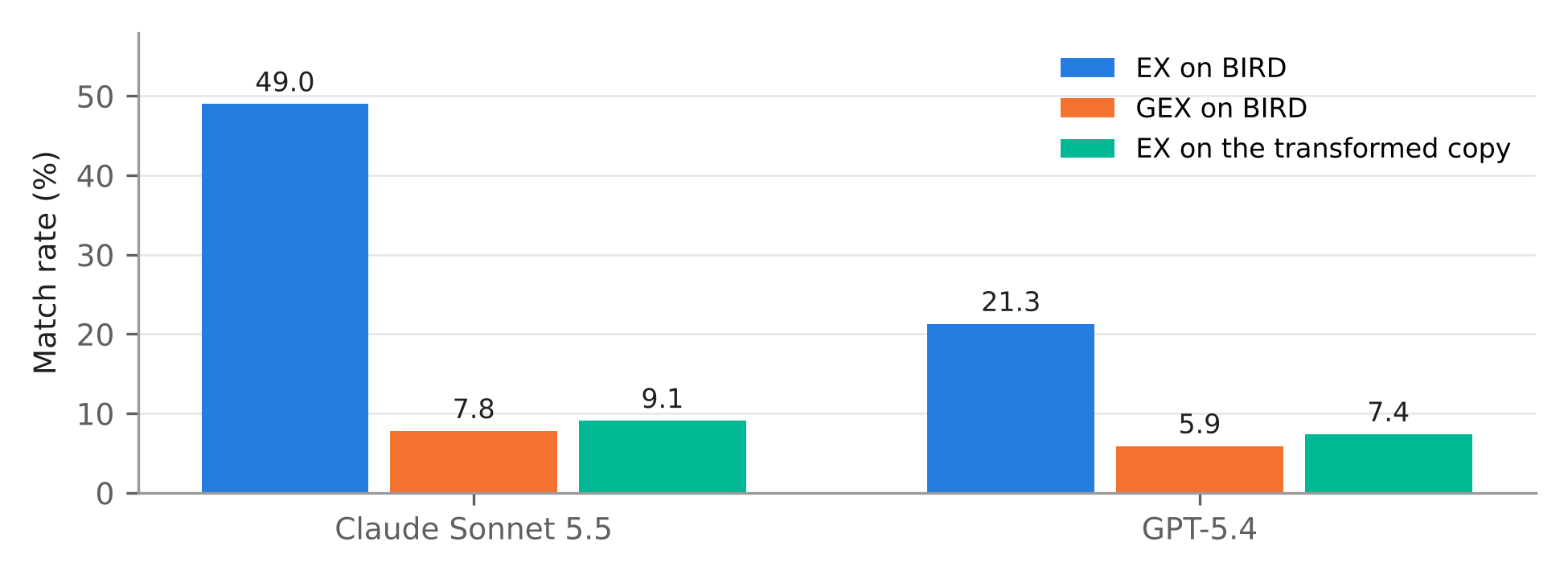}
\caption{Figure 2. Incomplete top-5 retrievals, frontier models (408
cases per model): match rate under EX and GEX on BIRD, and EX when the
same cases are regenerated on the transformed copy (Table 1).}
\end{figure}

\textbf{Where the tables come from.} In incomplete top-5 cases on the
400-question set, Sonnet writes 336 unshown table names; 322 (96\%) name
exactly a reference table missing from the prompt, and 81\% of all 336
do not appear as whole words in the question or evidence. In an earlier
analysis, a looser substring check (underscores read as spaces), counted
per query over all retrieved conditions, found the unshown table's name
in the question or evidence for about 60\% of Sonnet's queries that use
an unshown table (n = 250; this 60\% and the 81\% above use different
units and case sets). Shen (2026) reports a similar pattern on BIRD when
reference tables are removed (Section 8). The prompt carries no
foreign-key declarations. A missing name can therefore come only from
the question, the evidence, inference from column names (a column such
as \texttt{publisher\_id} suggests a \texttt{publisher} table), or
familiarity with the schema. Removing the database header (and with it
the instruction that all shown tables come from one database) lowers the
share of incomplete hybrid@5 cases (125 on the 400-question set) in
which Sonnet writes an unshown table from 49.6\% to 42.4\%; removing the
evidence lowers it to 40.0\%. Neither removes the behavior (one run
each, no significance test; repeating the unchanged prompts gave
52.8\%). Scrambling every integer key group (version 1's rule, which
also scrambled zip codes) removes 39 of Sonnet's matches (22 questions)
and 17 of GPT-5.4's across all 1,715 cases per model, with the same
counts under all four mappings (under the final rules, checks 3 and 4
together remove 39 and 18; Section 5.2). All 39 of Sonnet's are also
lost on the order-preserving copy. Of these, 17 compare a key with a
constant the prompt never gives, such as \texttt{district\_id~=~1} for
Prague; 15 compare it with a constant the prompt gives (under version 1
these include natural keys such as years, which the final rules no
longer scramble); 1 uses a key in ORDER BY, MIN/MAX or a range; and 6
show none of these patterns. 21 of them come from one database
(superhero). Under the final rule, zip codes keep their values, and the
natural-key check instead removes the zip-range answers for Maryland
(one each for Qwen 32B, Sonnet and GPT-5.4). On the BEAVER enterprise
warehouse, we did not observe Sonnet reading an unshown table on any of
231 questions (Appendix B). On complete top-5 retrievals, EX and GEX
coincide for every model, and with the reference tables they differ by
one Qwen 32B case (financial 108, whose reference breaks a tie by row
order; Appendix D): the over-credit sits where a retrieval evaluation
most needs an accurate score.

\hypertarget{public-gex-more-closely-predicts-pooled-execution-match-on-the-transformed-copy}{%
\subsection{5.2 Public GEX more closely predicts pooled execution match
on the transformed
copy}\label{public-gex-more-closely-predicts-pooled-execution-match-on-the-transformed-copy}}

\par\noindent\begin{minipage}{\linewidth}
\textbf{Table 2.} Public score minus execution match on the transformed
copy, points, 95\% question-bootstrap intervals; 343 questions.
Differences are computed from case counts, so they can differ by 0.1
from differences of the rounded rates in Table 1. Cases per model, by
row: 408, 621, 343, 343 and 1,715.\par\medskip
\noindent\begin{tabular}{@{}
  >{\raggedright\arraybackslash}p{(\columnwidth - 8\tabcolsep) * \real{0.2000}}
  >{\raggedright\arraybackslash}p{(\columnwidth - 8\tabcolsep) * \real{0.2000}}
  >{\raggedright\arraybackslash}p{(\columnwidth - 8\tabcolsep) * \real{0.2000}}
  >{\raggedright\arraybackslash}p{(\columnwidth - 8\tabcolsep) * \real{0.2000}}
  >{\raggedright\arraybackslash}p{(\columnwidth - 8\tabcolsep) * \real{0.2000}}@{}}
\toprule\noalign{}
\begin{minipage}[b]{\linewidth}\raggedright
Condition
\end{minipage} & \begin{minipage}[b]{\linewidth}\raggedright
Sonnet: EX
\end{minipage} & \begin{minipage}[b]{\linewidth}\raggedright
Sonnet: GEX
\end{minipage} & \begin{minipage}[b]{\linewidth}\raggedright
GPT-5.4: EX
\end{minipage} & \begin{minipage}[b]{\linewidth}\raggedright
GPT-5.4: GEX
\end{minipage} \\
\midrule\noalign{}
Top 5, incomplete & +40.0 {[}33.8, 46.0{]} & \textminus{}1.2 {[}\textminus{}3.2, 0.5{]} &
+14.0 {[}9.6, 18.6{]} & \textminus{}1.5 {[}\textminus{}3.3, 0.0{]} \\
Top 5, complete & \textminus{}0.2 {[}\textminus{}2.0, 1.6{]} & \textminus{}0.2 {[}\textminus{}2.0, 1.6{]} & +0.3
{[}\textminus{}2.7, 3.3{]} & +0.3 {[}\textminus{}2.7, 3.3{]} \\
hybrid@15 & +4.1 {[}1.2, 7.0{]} & +0.3 {[}\textminus{}2.0, 2.6{]} & \textminus{}1.2 {[}\textminus{}4.7,
2.0{]} & \textminus{}2.6 {[}\textminus{}5.8, 0.6{]} \\
Reference tables & \textminus{}1.2 {[}\textminus{}3.8, 1.5{]} & \textminus{}1.2 {[}\textminus{}3.8, 1.5{]} & \textminus{}1.5
{[}\textminus{}4.4, 1.5{]} & \textminus{}1.5 {[}\textminus{}4.4, 1.5{]} \\
All conditions & +10.0 {[}7.8, 12.4{]} & \textminus{}0.5 {[}\textminus{}1.7, 0.6{]} & +2.9
{[}0.7, 5.2{]} & \textminus{}1.0 {[}\textminus{}2.8, 0.8{]} \\
\bottomrule\noalign{}
\end{tabular}
\end{minipage}\par\medskip

The overstatement is concentrated where retrieval failed, and it
persists for Sonnet even at 15 tables, where hybrid retrieval is
complete for about 94\% of BIRD dev questions (Appendix B; EX +4.1
{[}1.2, 7.0{]}, GEX +0.3). For GPT-5.4 at 15 tables, GEX is slightly
further from the copy than EX (\textminus{}2.6 versus \textminus{}1.2; Table 2). With exactly
the reference tables shown, neither public score differs significantly
from execution match on the copy (Table 2); the copy changes both names
and keys, and the intervals allow a modest difference. This control
cannot show what a model could infer about a table it was not shown; the
copy removes table-name clues as well as the benefit of remembered table
names and integer ID values (Section 4).

\textbf{Case by case, and which check does the work.} Table 3 adds GEX's
checks one step at a time and measures agreement with the copy's
verdict.

\par\noindent\begin{minipage}{\linewidth}
\textbf{Table 3.} Case-by-case agreement with the transformed copy's
verdict: share of cases that agree (\%), Cohen's kappa, and the paired
gain in agreement from each step (percentage points, 95\%
question-bootstrap interval). Gains are computed from case counts, so
they can differ by 0.1 from differences of the rounded rows.\par\medskip
\noindent\begin{tabular}{@{}
  >{\raggedright\arraybackslash}p{(\columnwidth - 8\tabcolsep) * \real{0.3191}}
  >{\raggedright\arraybackslash}p{(\columnwidth - 8\tabcolsep) * \real{0.1489}}
  >{\raggedright\arraybackslash}p{(\columnwidth - 8\tabcolsep) * \real{0.1915}}
  >{\raggedright\arraybackslash}p{(\columnwidth - 8\tabcolsep) * \real{0.1489}}
  >{\raggedright\arraybackslash}p{(\columnwidth - 8\tabcolsep) * \real{0.1915}}@{}}
\toprule\noalign{}
\begin{minipage}[b]{\linewidth}\raggedright
Score
\end{minipage} & \begin{minipage}[b]{\linewidth}\raggedright
Sonnet: agree / kappa
\end{minipage} & \begin{minipage}[b]{\linewidth}\raggedright
Sonnet: gain
\end{minipage} & \begin{minipage}[b]{\linewidth}\raggedright
GPT-5.4: agree / kappa
\end{minipage} & \begin{minipage}[b]{\linewidth}\raggedright
GPT-5.4: gain
\end{minipage} \\
\midrule\noalign{}
EX & 85.8\% / 0.71 & & 89.2\% / 0.78 & \\
+ shown tables only & 93.1\% / 0.86 & +7.3 {[}5.8, 9.0{]} & 91.8\% /
0.84 & +2.7 {[}1.7, 3.8{]} \\
+ checks 3 and 4 (GEX) & 95.2\% / 0.90 & +2.0 {[}1.0, 3.1{]} & 92.5\% /
0.85 & +0.7 {[}0.1, 1.5{]} \\
\bottomrule\noalign{}
\end{tabular}
\end{minipage}\par\medskip

Table 3 shows that the shown-tables check accounts for most of the
improvement in agreement, and practitioners could adopt it on its own.
The rest of GEX adds agreement for both models, with intervals that
exclude zero, more for Sonnet (+2.0) than for GPT-5.4 (+0.7). The
transformed copy shares its ID mapping with one of check 3's four copies
(Section 4). Requiring a match only on the other three changes none of
the 8,575 version-3 verdicts, so Tables 2 to 4 are the same without the
shared mapping. Of the matches this second step removes under the final
rules, 37 of 39 (Sonnet) and 15 of 18 (GPT-5.4) also fail on the copy;
Section 5.1's 39 and 17 count a different set, under version 1's
all-integer scrambling. Scrambling catches answers that read only the
shown tables but hard-code an ID. Of the matches GEX removes, fresh SQL
on the copy fails in 171 of 181 for Sonnet (94.5\%) and 63 of 68 for
GPT-5.4 (92.6\%). This is not guaranteed, because the copy's verdicts
come from new generations that could find another valid route, but it is
expected, since the copy removes the names and ID values these matches
used. What is built in is the choice of target: checks 2 and 3 mirror
the two changes that define the copy, so this agreement shows that GEX
anticipates this copy, not any private schema. The reference-tables
control, where neither check removed a frontier-model match, shows no
significant gap. The copy shares GEX's blind spots (string literals,
natural keys, undeclared keys), so the transfer test cannot measure
GEX's misses there.

\hypertarget{gex-more-closely-estimates-the-size-of-retrieval-effects}{%
\needspace{14\baselineskip}
\subsection{5.3 GEX more closely estimates the size of retrieval
effects}\label{gex-more-closely-estimates-the-size-of-retrieval-effects}}

\par\noindent\begin{minipage}{\linewidth}
\textbf{Table 4.} Four retrieval effects, in points, under each public
score and on the transformed copy (same questions). An asterisk marks a
public estimate whose difference from the copy's estimate has a 95\%
question-bootstrap interval excluding 0. The first row compares
different groups of cases and is descriptive (its asterisks are shown
for reference only).\par\medskip
\noindent\begin{tabular}{@{}
  >{\raggedright\arraybackslash}p{(\columnwidth - 12\tabcolsep) * \real{0.3721}}
  >{\raggedright\arraybackslash}p{(\columnwidth - 12\tabcolsep) * \real{0.1047}}
  >{\raggedright\arraybackslash}p{(\columnwidth - 12\tabcolsep) * \real{0.1047}}
  >{\raggedright\arraybackslash}p{(\columnwidth - 12\tabcolsep) * \real{0.1047}}
  >{\raggedright\arraybackslash}p{(\columnwidth - 12\tabcolsep) * \real{0.1047}}
  >{\raggedright\arraybackslash}p{(\columnwidth - 12\tabcolsep) * \real{0.1047}}
  >{\raggedright\arraybackslash}p{(\columnwidth - 12\tabcolsep) * \real{0.1047}}@{}}
\toprule\noalign{}
\begin{minipage}[b]{\linewidth}\raggedright
Effect
\end{minipage} & \begin{minipage}[b]{\linewidth}\raggedright
Sonnet EX
\end{minipage} & \begin{minipage}[b]{\linewidth}\raggedright
Sonnet GEX
\end{minipage} & \begin{minipage}[b]{\linewidth}\raggedright
Sonnet copy
\end{minipage} & \begin{minipage}[b]{\linewidth}\raggedright
GPT-5.4 EX
\end{minipage} & \begin{minipage}[b]{\linewidth}\raggedright
GPT-5.4 GEX
\end{minipage} & \begin{minipage}[b]{\linewidth}\raggedright
GPT-5.4 copy
\end{minipage} \\
\midrule\noalign{}
Complete minus incomplete, top 5 & +22.0* & +63.2 & +62.1 & +38.4* &
+53.9 & +52.1 \\
Hybrid minus BM25, top 5 & +4.7* & +13.4 & +13.1 & +7.0 & +10.2 &
+9.6 \\
Reranked minus hybrid, top 5 & \textminus{}2.6 & \textminus{}7.9* & \textminus{}4.7 & \textminus{}2.9 & \textminus{}5.8 &
\textminus{}6.1 \\
hybrid@15 minus hybrid@5 & +3.5* & +11.4 & +11.7 & +7.3* & +9.9 &
+12.2 \\
\bottomrule\noalign{}
\end{tabular}
\end{minipage}\par\medskip

\begin{figure}[H]
\centering
\includegraphics[width=1\textwidth,height=\textheight]{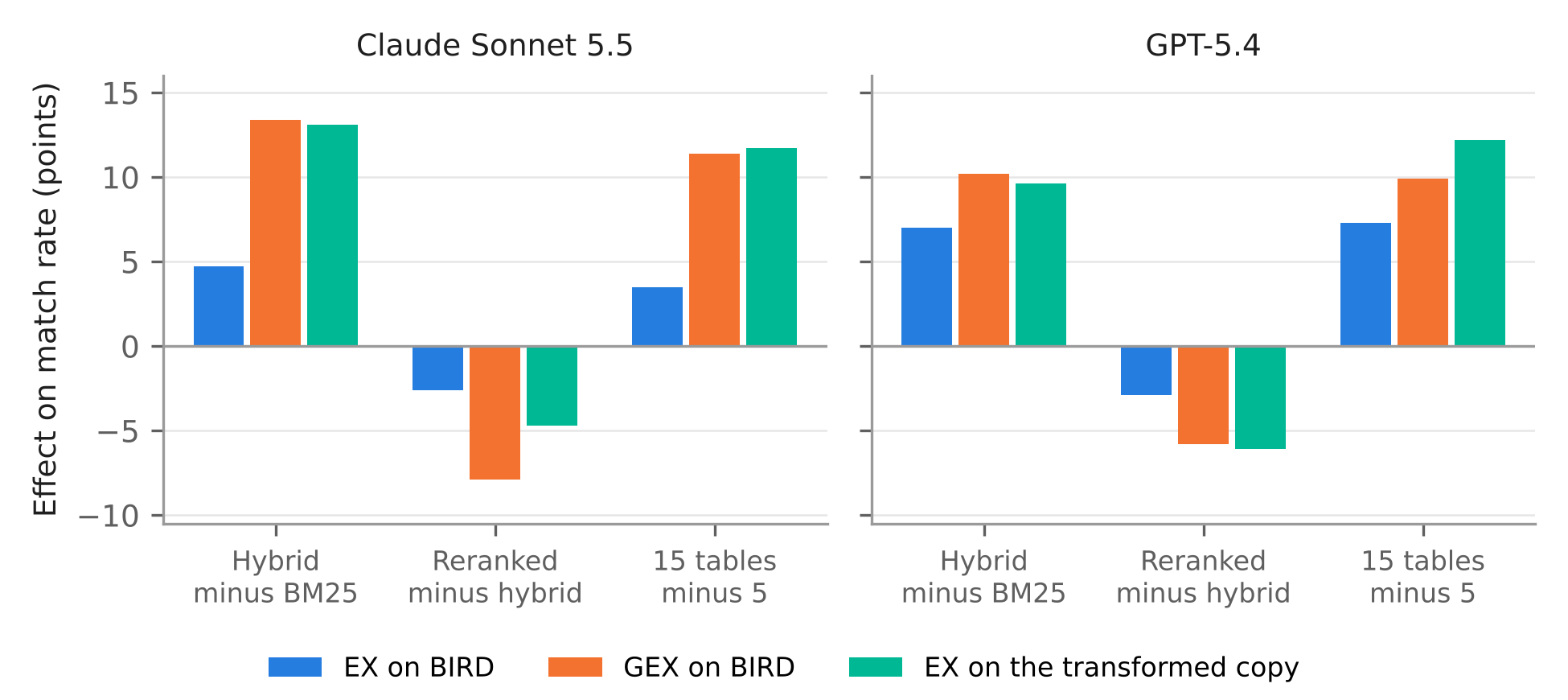}
\caption{Figure 3. Three retrieval configuration changes: the effect in
points under each public score and on the transformed copy (values in
Table 4). EX understates every positive effect; GEX is closer to the
copy in five of the six comparisons.}
\end{figure}

Across the three configuration changes and two generators (six
comparisons; Table 4 and Figure 3), both public scores get the direction
of every effect right. However, EX often understates how much the
configuration matters. Its mean absolute error relative to the copy is
4.9 points, compared with 1.2 for GEX, and GEX is the closer estimate in
five of six (descriptive, from the paired differences; the comparisons
share questions). The shown-tables check alone, which needs no
scrambling, already brings the error to 1.7 points, so most of the
improvement comes from it. EX's errors are largest for Sonnet; for
GPT-5.4 alone, the mean absolute error is 3.6 for EX versus 1.1 for GEX.
For Sonnet, 15 tables instead of 5 gain 11.7 points on the copy; EX
predicts 3.5 and GEX 11.4. The exception is the reranker for Sonnet,
where EX (\textminus{}2.6) is closer to the copy (\textminus{}4.7) than GEX (\textminus{}7.9): GEX can
overstate a magnitude. This is the only one of the six comparisons where
GEX's difference from the copy has an interval excluding zero (\textminus{}3.2
{[}\textminus{}6.1, \textminus{}0.3{]}); we have not established why. With six intervals, at
least one would exclude zero by chance with probability about 0.26 if
GEX were unbiased and the comparisons independent, so this exception is
weak evidence of a systematic overstatement. The first row compares
different groups of cases (complete versus incomplete retrievals) and is
descriptive: Sonnet's gap is 62.1 points on the copy, 22.0 under EX and
63.2 under GEX. The copy is stricter than a private schema with
descriptive names, where a model could infer some unshown tables; we did
not estimate the size of these configuration effects on such schemas.
For the open models, EX and GEX estimates of the three configuration
effects differ by at most 1.5 points, because these models rarely
recover what retrieval missed.

\hypertarget{which-retrieval-metric-to-monitor}{%
\subsection{5.4 Which retrieval metric to
monitor}\label{which-retrieval-metric-to-monitor}}

Teams track retrieval on a labeled evaluation set (with reference
tables) without labeling every answer, so a retrieval metric should
predict grounded answers for whichever generator runs. Per generator, we
measure how well each metric separates GEX successes from failures (area
under the receiver operating characteristic curve, AUC, over 1,372 cases
per generator: 343 questions by four retrieved conditions). Recall@K is
the share of reference tables in the top K. Complete@K is 1 when all of
them are there. Precision@K is the share of the top K that are reference
tables, and F1@K is the harmonic mean of precision@K and recall@K.
nDCG@K rewards reference tables ranked higher. Table 5 gives the
results.

\par\noindent\begin{minipage}{\linewidth}
\textbf{Table 5.} Range of AUC against GEX across the five generators,
and the spread across generators (largest minus smallest AUC, from
unrounded values) against GEX and against EX. Last column: rank
agreement with GEX over the four conditions (Spearman's rho, the same
for all five generators). Because recall@K and complete@K favor larger
budgets and precision@K smaller ones by construction, rank agreement
over budgets is partly built in; the order of the three top-5 retrievers
is the more informative part, and precision@K is not ranked. Rank
agreement is descriptive across the four tested conditions. F1@K ranks
hybrid@5 highest.\par\medskip
\noindent\begin{tabular}{@{}
  >{\raggedright\arraybackslash}p{(\columnwidth - 8\tabcolsep) * \real{0.2000}}
  >{\raggedright\arraybackslash}p{(\columnwidth - 8\tabcolsep) * \real{0.2000}}
  >{\raggedright\arraybackslash}p{(\columnwidth - 8\tabcolsep) * \real{0.2000}}
  >{\raggedright\arraybackslash}p{(\columnwidth - 8\tabcolsep) * \real{0.2000}}
  >{\raggedright\arraybackslash}p{(\columnwidth - 8\tabcolsep) * \real{0.2000}}@{}}
\toprule\noalign{}
\begin{minipage}[b]{\linewidth}\raggedright
Metric
\end{minipage} & \begin{minipage}[b]{\linewidth}\raggedright
AUC against GEX
\end{minipage} & \begin{minipage}[b]{\linewidth}\raggedright
Spread, GEX
\end{minipage} & \begin{minipage}[b]{\linewidth}\raggedright
Spread, EX
\end{minipage} & \begin{minipage}[b]{\linewidth}\raggedright
Rank agreement with GEX
\end{minipage} \\
\midrule\noalign{}
recall@K & 0.732 to 0.774 & 0.043 & 0.122 & +1.00 \\
complete@K & 0.729 to 0.768 & 0.039 & 0.115 & +1.00 \\
nDCG@K & 0.712 to 0.764 & 0.052 & 0.100 & +1.00 \\
F1@K & 0.598 to 0.626 & 0.028 & 0.086 & \textminus{}0.20 \\
precision@K & 0.547 to 0.571 & 0.024 & 0.059 & not ranked \\
\bottomrule\noalign{}
\end{tabular}
\end{minipage}\par\medskip

Against EX, complete@K's AUC for Sonnet is 0.593, which would suggest
that retrieval metrics cannot be trusted with strong generators; against
GEX it is 0.768, in line with the open models. The choice of downstream
target substantially changes the measured predictive value of the
retrieval metric. Part of this association could be built in, since
GEX's shown-tables check depends on what retrieval returns. Execution
match on the transformed copy comes from fresh generations and applies
no such check. The copy removes the semantic cues in the original names,
though a correct guess or a coincidental match remains possible. The
AUCs against it are nearly the same: complete@K 0.761 {[}0.731, 0.790{]}
for Sonnet and 0.727 {[}0.700, 0.752{]} for GPT-5.4, compared with 0.768
and 0.732 for GEX (95\% question-bootstrap intervals, 1,000 draws). So
retrieval completeness predicts execution match on this copy too, where
opaque table names remove those cues. This does not rule out that part
of the association is built in. All four ranked metrics order the three
top-5 retrievers alike. On the copy too, hybrid@15 is the best condition
for both frontier models, so recall@K, complete@K and nDCG@K still
select it, while F1@K favors hybrid@5 because precision rewards small
budgets that leave tables out. Once retrieval is complete, the retrieval
features that still vary (such as nDCG and precision; recall and
completeness are then constant) carry little further signal (AUC 0.489
to 0.551 against GEX, 0.501 to 0.545 against the copy). A learned score
fitted on all features does no better than recall@K on a held-out
database: when the held-out predictions are pooled per generator, its
AUC is 0.679 to 0.733, and recall@K scores higher for all five
generators (0.732 to 0.774).

\hypertarget{audit-is-gexs-credit-deserved}{%
\needspace{8\baselineskip}
\section{6 Audit: is GEX's credit
deserved?}\label{audit-is-gexs-credit-deserved}}

The transfer test shows that GEX predicts execution match on the copy.
An audit asks whether its credit is deserved, as judged by an LLM panel
with a fixed rubric.

\textbf{Sample and protocol.} The audit was drawn under GEX version 1,
before versions 2 and 3 existed. We take all top-5 and top-15 cases of
the five generators, deduplicated on (generator, question, SQL), keeping
the first condition in the order BM25@5, hybrid@5, reranked@5, hybrid@15
(4,871 cases). Of these, 1,226 represent a query the generator wrote in
two or more conditions; keeping a different condition would change the
stratum of 51 (1.0\% of the sampling frame). Under version 1, the 4,871
retained cases fall into four strata: credit GEX removes (S1, 308), GEX
credit with complete retrieval (S2, 1,623), no match (S3, 2,867) and GEX
credit with incomplete retrieval (S4, 73). We sample 50, 30, 30 and 10
(S2 and S3 as 6 per generator) and weight each case by its stratum size
over the number drawn. Weighting S2 and S3 by their generator cells
instead, as they were drawn, changes each displayed score in Table 6 by
at most 0.8 points (GEX version 1 minus EX: +10.2 {[}8.0, 12.2{]}). The
120 cases come from 90 distinct questions (at most 4 per question). Each
case is judged in two stages, blind to stratum and generator: without
the reference (is the query correct? Does it use a table or value given
nowhere in the prompt?), then with it (final verdict on the query, and
whether the reference itself is right). An answer is
\emph{panel-grounded} if correct after stage 2 and free of outside
knowledge; this differs from GEX's mechanical notion of grounded, which
does not require correctness.

\textbf{A three-family panel.} Claude Sonnet 5.5 and GPT-5.4 judge
through their APIs without tools; Google's Gemini 4 Neon judges through
a chat interface and, in stage 1 of the audit, checks table and value
names with its own code (Appendix C). All use one fixed rubric. A
judge's vote is excluded from the panel verdict for SQL from its own
model family, as a precaution against self-preference in LLM judges
(raised by Zheng et~al., 2023, and shown by Panickssery et~al., 2024).
On the audit's 46 Sonnet cases (unweighted), the Claude judge called
87\% of Sonnet's SQL correct, Gemini 4 Neon 93\% and GPT-5.4 52\%
(GPT-5.4's 4 ``unsure'' counted as not correct). The within-family
exclusion is a precaution; these marginal rates cannot by themselves
show or rule out self-preference. The majority of eligible judges
decides, and ties give no verdict. Cases from Sonnet, GPT-5.4 and
gpt-oss-120b (an OpenAI model, like GPT-5.4) therefore have two eligible
judges and the open Qwen models three; Gemini 4 Neon is one of the two
for every Sonnet, GPT-5.4 and gpt-oss-120b case. The panel decides 114
of 120 cases. The 6 undecided are all two-judge ties (3 Sonnet, 2
gpt-oss-120b and 1 GPT-5.4; 3 in S1, 2 in S3 and 1 in S4) and are
dropped without reweighting. Reweighting to decided counts changes each
displayed EX and version-1 estimate by at most 1.4 points, and version
1's gain in deserved credit over EX (10.1 points; Table 6) becomes
+10.6. Judges agree most on what GEX checks mechanically (outside
knowledge, kappa 0.83 to 0.93; grounded, 0.80 to 0.83) and least on
correctness (0.40 to 0.75).

\par\noindent\begin{minipage}{\linewidth}
\textbf{Table 6.} Scores against the panel, weighted by stratum (each
case by its stratum size over cases drawn), with 95\% bootstrap
intervals over decided cases within strata. Credit that is deserved is
precision; grounded answers credited is recall (paired intervals for its
changes are in the text). Cases are deduplicated top-5 and top-15
outputs among those the panel decided; the generator-cell weighting is
reported above. The sample was drawn after GEX version 1 was fixed
(version 1 was designed from the same runs, but not from these cases);
version 3 was refined partly from this audit's S1 cases, so its row, and
the shown-tables row (version 3's rule), are consistency checks only.\par\medskip
\noindent\begin{tabular}{@{}lll@{}}
\toprule\noalign{}
Score & Credit that is deserved & Grounded answers credited \\
\midrule\noalign{}
EX & 82.2\% {[}73.6, 88.5{]} & 70.9\% \\
EX + shown tables only (v3 rule) & 89.3\% {[}80.1, 96.1{]} & 70.1\% \\
GEX v1 (fixed before the audit) & 92.3\% {[}82.3, 99.1{]} & 67.9\% \\
GEX v3 & 92.5\% {[}82.9, 99.2{]} & 69.8\% \\
\bottomrule\noalign{}
\end{tabular}
\end{minipage}\par\medskip

Table 6 gives the weighted scores. Part of the precision gain is built
in: stage 1 asks whether the query uses a table or value given nowhere
in the prompt, which GEX's shown-tables and natural-key checks test
mechanically (and one judge checked names with code in stage 1; Appendix
C). The informative parts are how often GEX's removals are grounded
anyway (11 of 47 under version 1) and how often its credits are
panel-grounded: 28 of 30 in S2 (GEX credit, complete retrieval) but 6 of
9 in S4 (GEX credit, incomplete retrieval). Every score is judged on the
same cases, so the paired difference is the test. Because the 114
decided cases come from 87 questions, paired intervals below resample
whole questions (keeping the stratum weights); intervals that resample
cases within strata, as in Table 6, follow after a semicolon. GEX
version 1 raises deserved credit by 10.1 points {[}5.8, 16.1; 7.9,
12.2{]} over EX and lowers grounded answers credited by 3.0 {[}1.0, 5.9;
1.4, 4.6{]}. Version 3 keeps that precision (+10.3 {[}6.0, 16.3; 8.4,
12.2{]}) with a smaller recall loss of 1.1 points {[}0.2, 2.5; 0.2,
2.2{]}. When the panel is rebuilt without each judge in turn, version
1's gain is 10.5 to 11.1 points and version 3's 10.7 to 11.2 (without
Gemini 4 Neon, each Sonnet, GPT-5.4 and gpt-oss-120b case is decided by
one judge). These are panel judgments with wide individual intervals;
the transformed copy (Section 5) remains the judge-free test. EX credits
70.9\% of panel-grounded answers, against 67.9\% for GEX version 1 and
69.8\% for version 3. Most of the shortfall comes from answers that fail
to match the reference, which Section 7 partly addresses; for GEX, the
rest are matches its grounding checks reject.

\hypertarget{gdm-grounded-data-match-for-deployment}{%
\needspace{8\baselineskip}
\section{7 GDM: grounded data match for
deployment}\label{gdm-grounded-data-match-for-deployment}}

GEX keeps a strict, BIRD-style comparison so that it stays close to
published scores. A team scoring its own system usually compares results
leniently: an answer with an extra column, or with a percent instead of
a fraction, still counts as right. GDM keeps that leniency and adds
GEX's grounding checks as a gate. We define and test the metric itself;
per-question weights and the handling of wrong references are deployment
practice, discussed at the end of this section but not evaluated.

\textbf{Definition.} For one case:

\begin{enumerate}
\def\labelenumi{\arabic{enumi}.}
\tightlist
\item
  \textbf{Data match} against a set of accepted references. Rows are
  compared as a set; text ignores case and surrounding spaces; integers
  compare exactly and other numbers are compared to 6 significant
  digits; column order and extra columns are ignored (two empty results
  match without comparing their column counts; otherwise each reference
  column must map to a distinct column of the result; the search stops
  after 5,000 candidate mappings and then reports no match; results over
  100,000 rows are not compared); a whole numeric column may be a
  percent instead of a fraction. Scaling by 100 (either way) is tried on
  any numeric column, so a count wrong by a factor of 100 can pass; a
  deployment can restrict scaling to rate columns.
\item
  \textbf{Grounding gate:} GEX's checks 2 to 4. For an answer that
  matches only under the lenient comparison, ``still matches on the
  scrambled copies'' uses the same comparison.
\item
  \textbf{GDM = 1} exactly when both hold. A match that fails the gate
  scores 0 and is reported as \textbf{right but ungrounded}: a lenient
  match rejected by the grounding checks.
\end{enumerate}

\needspace{8\baselineskip}
In full, with the comparison on the scrambled copies also lenient:

\[
\begin{aligned}
\mathrm{GDM}(c) = {} & \big(\exists\, r \in R:\ \mathrm{dm}(q, r, D) \wedge \forall D' \in \mathrm{copies}(D):\ \mathrm{dm}(q, r, D')\big) \\
& \wedge\; \big(\mathrm{tables}(q) \subseteq \mathrm{shown}(c) \cup \mathrm{ev}(c)\big) \;\wedge\; \big(\mathrm{nat}(q) \subseteq \mathrm{given}(c)\big)
\end{aligned}
\]

where \(R\) is the set of accepted references (one per question in our
BIRD runs) and \(\mathrm{dm}\) the lenient data match above. One
reference must match on the original database and on every copy; a
reference whose result changes row count on the copies cannot test check
3; our BIRD cohort excludes such questions, and the release scorer marks
check 3 as not applicable for them.

In our runs, an answer that already matches strictly keeps its strict
verdict on the scrambled copies, and the lenient comparison there was
run only for answers that match only leniently (the \emph{conditional
rule}; the formula above, lenient on the copies for every answer, is the
\emph{uniform rule}). The strict and lenient comparisons use different
numeric tolerances (six decimals versus six significant digits) and only
the lenient one scales by 100 and ignores text case, so this shortcut
can change a verdict in either direction, through numeric precision or
text case. In the scorer version tested before the reference guard of
Appendix D, which reproduces 8,564 of the experiment's 8,575 GDM
verdicts, the uniform and conditional rules agree on all 8,575 cases;
the 11 parity differences come from query execution, not from the rule
(Appendix D).

\textbf{Ungrounded credit.} Over \(N\) evaluated cases,

\[U = \frac{1}{N}\sum_{i=1}^{N} \big[\mathrm{dm}(c_i) - \mathrm{GDM}(c_i)\big],\]
where \(\mathrm{dm}(c_i) = 1\) if \(\mathrm{dm}(q, r, D)\) holds for
some \(r \in R\) (the lenient data match of case \(c_i\) before the
gate) and 0 otherwise. \(U\) is the share of all cases that match
leniently but fail the grounding checks: credit at risk, not a measured
failure rate in deployment.

\textbf{Why a gate and not a weight.} Partial credit for ungrounded
matches risks rewarding execution success that may not persist under
schema or identifier transformation. We tested this instead of assuming
it. A blend that adds credit for right-but-ungrounded answers and for
partial cell overlap was fitted on all databases but one and scored on
the held-out one. It gives ungrounded answers 0 to 10\% credit and
predicts the copy no better than the gate (Brier 0.0536 for both).
Pooled over both frontier models, lenient data match without the gate
overstates lenient data match on the copy by 7.2 points; GDM is within
0.4.

\textbf{Two rounds of testing, each declared first.} GDM's target is
lenient data match on the transformed copy, as GEX's is strict execution
match there, so each score is tested against its own target. Round 1:
GDM predicts its target within 1 point (Sonnet \textminus{}0.2 {[}\textminus{}1.3, 0.9{]},
GPT-5.4 \textminus{}0.6 {[}\textminus{}2.3, 1.0{]}) and agrees with it case by case at kappa
0.912 and 0.869. For reference, GEX agrees with its own target at 0.902
and 0.850; the targets differ, so these are not a head-to-head
comparison. Answers that match only under the lenient comparison also
match leniently on the copy in 86\% (Sonnet) and 92\% (GPT-5.4) of
cases. Round 1 failed one criterion, that GDM's deserved credit on the
audit sample be no more than 1 point below GEX's: it was 88.3\% versus
GEX's 92.5\%. On the same sample, GDM's deserved credit exceeds EX's by
6.1 points (case-resampled interval {[}\textminus{}3.1, 12.1{]}), so the audit does
not show GDM more precise than EX. The declared consequence was to keep
GEX, and round 2 was declared only after this result. The gap comes from
one case. GDM credits two audit cases that GEX does not, both on one
question whose reference lists distinct locations without the count the
question asks for; the panel calls one grounded and the other not, and
the latter carries a stratum weight of 95.6. The audit predates GDM and
holds too few changed verdicts to test it.

Round 2 therefore drew 40 fresh cases, none from an audit question, that
GDM credits and GEX does not, and the same panel judged them. Its
declared bar required at least 10 credited cases with a panel verdict,
at least two thirds of them grounded, and GDM's round-1 transfer and
gate-versus-weight criteria to pass again (these two reused round-1 data
and are not independent tests). The panel decides 39 of the 40 and calls
37 grounded (35 of 38 decided without Gemini 4 Neon's votes, still above
the bar): percent versus fraction 13 of 13, value format 6 of 6, extra
columns 18 of 20. The sample drew percent and format cases first, so it
over-represents them. This is evidence about the answers GDM adds, not a
new estimate of precision over all its credits. A refinement derived
from the two round-1 cases and declared before scoring (dropping columns
must not merge distinct rows) agreed with the panel less on the fresh
cases (89.7\% versus 94.9\%). It was not adopted: a rule tuned on one
question did not generalize.

\par\noindent\begin{minipage}{\linewidth}
\textbf{Table 7.} Scores on BIRD, all conditions, 343 questions, \%.
Last column: right but ungrounded, U (lenient data match minus GDM).\par\medskip
\noindent\begin{tabular}{@{}lllll@{}}
\toprule\noalign{}
Generator & EX & GEX & GDM & Right but ungrounded (U) \\
\midrule\noalign{}
Qwen 14B & 46.4 & 45.1 & 47.8 & 1.4 \\
Qwen 32B & 47.7 & 45.9 & 48.4 & 1.7 \\
gpt-oss-120b & 42.1 & 40.9 & 46.2 & 1.2 \\
Sonnet & 64.8 & 54.2 & 59.9 & 11.2 \\
GPT-5.4 & 49.2 & 45.2 & 51.4 & 4.0 \\
\bottomrule\noalign{}
\end{tabular}
\end{minipage}\par\medskip

\textbf{How to read it} (Table 7). GDM is the proposed headline for a
team's own test set. Right but ungrounded is the risk: for Sonnet, the
grounding checks reject 11.2 points of what a lenient data match
reports. We did not check case by case which of these answers fail on
the copy, and the natural-key rule, for one, can reject an answer that
still works. GDM minus GEX is a net difference: answers only GDM credits
minus answers only GEX credits (the strict and lenient comparisons treat
numbers and text differently, so a GEX credit can in principle lose GDM
credit). On BIRD, all 386 changed verdicts were GDM-only credits.
Leniency is not free: the panel rejected 2 of the 20 extra-column
answers in the fresh sample, so extra columns are where GDM can
over-credit. A system that returns very wide results (such as
\texttt{SELECT~*}) could exploit this, so a deployment may want to cap
extra columns. GDM has been tested on BIRD only, not on a private test
set.

\textbf{Deployment practice (not evaluated).} Weight questions by
production traffic or business criticality, with the weights fixed
before scoring. Handle wrong references by review: when a reviewer
confirms a reference is wrong, replace it; when a question has two valid
readings, add the second as another accepted reference. A simple
consensus flag (three generators agree on an answer other than the
reference) proved a poor trigger: it flagged 78 of 343 questions, and
the panel confirmed only 3 of 15 flagged audit cases. Keep flagged
questions in the score until reviewed; on hybrid@5 with questions
weighted equally, dropping them raised GDM by about 10 points on average
across the five models.

\textbf{Cost.} The parse checks take milliseconds; in our BIRD run,
building four scrambled copies and rerunning about 5,300 distinct
queries took under 20 minutes on one cloud CPU. A practical schedule is
to run data match and the parse checks on every experiment, and the full
GDM before a release, on a test database holding only the tables the
test set touches.

\hypertarget{related-work}{%
\needspace{8\baselineskip}
\section{8 Related work}\label{related-work}}

\textbf{Validity of execution scoring.} Execution match rejects correct
queries that differ in projection and accepts wrong ones that return the
right rows. Distilled test suites (Zhong et~al., 2020) generate random
databases by fuzzing and keep a small set that tells the gold query
apart from close variants, so a query must be right on many databases.
FLEX (Kim et~al., 2025) uses LLMs to emulate expert judgment and shows
that execution accuracy misjudges many queries; ETM (Ascoli et~al.,
2025) matches query structure instead, and ROSE (Pei et~al., 2026)
judges intent with an LLM and finds its gap to execution accuracy
widening for newer, stronger systems. Wretblad et al.~(2024) and Jin et
al.~(2026) find annotation errors, including wrong reference queries,
common in BIRD. Pourreza and Rafiei (2023) also document errors in
execution-based evaluation. Test suites catch wrong queries that return
the right rows by luck; GEX catches right queries that rely on
information the prompt did not supply. Their fuzzed databases can also
break some hard-coded IDs, but a test suite would pass a remembered and
correct join. GEX differs in perturbing only identifier keys, so data
meaning is preserved, and in checking which tables were shown.

\textbf{Lenient comparison.} Comparisons that ignore column order or
extra columns, and partial-credit scores such as the Soft F1 released
with BIRD Mini-Dev (BIRD-SQL Mini-Dev, 2024), address under-credit.
GDM's data match is of this kind and is not new on its own. Shen (2026)
applies a source-database lineage check to strict, set-based and
projection-tolerant comparisons alike. GDM checks instead which tables
were shown, whether the result survives ID remapping and which
natural-key literals were given; it reports the share of all evaluated
cases that match leniently but fail these checks, and we compare it with
lenient matching on the transformed copy.

\textbf{Contamination.} Magar and Schwartz (2022) separate memorization
from exploitation by comparing performance on data seen and unseen in
pretraining; the transformed copy applies that idea to a benchmark
schema. Ranaldi et al.~(2024) study contamination in text-to-SQL by
testing on an unseen dataset and by removing structural information from
the database, and SPENCE (Safarzadeh et~al., 2026) probes it by
paraphrasing the natural-language questions, finding little sensitivity
to paraphrase rank on BIRD. Key scrambling probes the data side: a model
can know a database's IDs and tables without having memorized its
questions. The transformed copy measures sensitivity to the combined
renaming and rekeying rather than detecting contamination directly.

\textbf{Robustness to schema changes.} Dr.Spider (Chang et~al., 2023),
Spider-Syn (Gan et~al., 2021a) and Spider-Realistic (Deng et~al., 2021),
all built on Spider (Yu et~al., 2018), perturb questions or schemas to
measure robustness, and Spider-DK (Gan et~al., 2021b) tests domain
knowledge the schema does not state. Several studies perturb schema
names; three are especially close to our copy. EvoSchema (Zhang et~al.,
2025a) renames and restructures BIRD tables and columns while keeping
the questions fixed. DoubleAgent (Elkholy et~al., 2026) rewrites table
and column names in Spider 2.0-Snow databases into cryptic
abbreviations, leaving questions and data unchanged, and reports a
baseline agent's execution accuracy falling by about 30 points (41.6\%
to 10.9\%, without external knowledge). Su et al.~(2026) cross schema
structure with name descriptiveness (anonymous, abbreviated,
descriptive) on a corrected BIRD subset and find that names move
accuracy more than structure does. Our copy renames tables but keeps
column names readable, and it is used not to measure robustness but as a
target for validating an evaluation metric: whether a score computed on
saved public SQL predicts the change measured by fresh generation.

\textbf{Schema retrieval.} MURRE (Zhang et~al., 2025b) and JAR (Chen et
al., 2024b) target complete multi-table retrieval, CORE-T (Soliman et
al., 2026) targets coherent, joinable table sets, and CRUSH4SQL
(Kothyari et~al., 2023) retrieves over pooled multi-database catalogs,
as we do. Rethinking Schema Linking (Nahid et~al., 2026) and TARGET (Ji
et~al., 2025) measure retrieval with downstream generation, and eRAG
(Salemi and Zamani, 2024) judges retrieval by its downstream effect for
retrieval-augmented generation in general. NIFT-SQL (Rao and Gopinath,
2026) scores tables with models trained on each customer's example
questions and reports complete@K on BEAVER. Maamari et al.~(2024) and
BudgetSchemaBench (Shen, 2026) study how much schema to show, and Luoma
and Kumar (2026) compare schema-subsetting methods on large schemas.
SNAILS (Luoma and Kumar, 2025) shows that the naturalness of identifier
names changes text-to-SQL accuracy; our copy uses opaque names on
purpose, so we read it as removing table-name clues as well as the
benefit of remembered table names. Shen also reports that when the gold
tables are removed on BIRD, 94.6\% of the predictions that still count
as correct (for its primary solver, gpt-5.4-mini) name a removed table
exactly; Shen calls this remaining accuracy a schema-memorization floor.
Shen further applies a sqlglot lineage check to its execution
comparisons that rejects queries reading tables outside the reference
database, and lists identifier randomization as future work. For queries
that read base tables, GEX further restricts those tables to ones shown
in the prompt or named in the evidence. Where Shen leaves identifier
randomization to future work, our transfer copy renames tables and
remaps identifier keys before generation, while check 3 remaps stored
key values before rerunning saved SQL. Our 96\% for Sonnet counts
unshown table names rather than correct predictions, so the two figures
are not directly comparable. We build on Shen's observation in three
ways. We measure how this behavior biases estimates of retrieval
improvements. We test whether a score computed from saved SQL recovers
the effect observed when the model writes fresh queries on a transformed
database. We show which retrieval metrics track grounded execution match
across generators on these runs.

\textbf{Enterprise text-to-SQL.} The systems evaluated on BEAVER (Chen
et~al., 2024a) reach low execution accuracy on its enterprise workloads.
Spider 2.0 (Lei et~al., 2025) evaluates enterprise workflows with
agents. BIRD-Ent and Spider-Ent (Ji et~al., 2026) expand query scope and
schema complexity for BIRD and Spider, and BIRD-Ent also adds
external-knowledge retrieval; the best retrieved-context execution
accuracies are 39.1\% on BIRD-Ent and 60.5\% on Spider-Ent. We add a
retrieval-to-answer measurement on BEAVER (Appendix B).

\hypertarget{recommendations-limitations-conclusion}{%
\needspace{8\baselineskip}
\section{9 Recommendations, limitations,
conclusion}\label{recommendations-limitations-conclusion}}

\textbf{Recommendations.}

\begin{enumerate}
\def\labelenumi{\arabic{enumi}.}
\tightlist
\item
  \textbf{Comparing components on a public benchmark:} report GEX (or at
  least its shown-tables check) next to execution match wherever
  retrieval can be incomplete. On BIRD, the two differ by 41.2 points on
  incomplete top-5 retrievals for Sonnet (EX 49.0\% versus GEX 7.8\%;
  Table 1).
\item
  \textbf{Scoring your own system before deployment:} GDM is a proposed
  deployment score, tested on BIRD only (Section 7); report it alongside
  GEX, and read it next to the right-but-ungrounded share \(U\) (lenient
  matches rejected by the grounding checks) and the shares of GDM-only
  and GEX-only credits (their difference is GDM minus GEX). Weight
  questions by production traffic where relevant, and fix wrong
  references by review rather than by dropping questions.
\item
  \textbf{Monitoring retrieval:} use recall@K or complete@K; on these
  four conditions, F1@K favored hybrid@5, which scored below hybrid@15
  on the copy. Measure the reference-tables baseline first: it shows how
  the generator does when given exactly the tables the reference query
  reads. Among complete cases, retrieval features added little signal on
  these runs.
\item
  \textbf{Changing a metric:} declare the change and its pass criteria
  before scoring it, and grade it on cases not used to design it. In
  this work, that rule rejected GEX version 2 and a GDM refinement that
  looked right on the cases that motivated them, and GDM's first round
  failed one criterion. Under its declared round-1 rule GDM was not
  adopted; we offer it as a proposal supported by a second, narrower
  test declared after that result (Section 7). Version 3's agreement
  criterion carried a tolerance set after version 2's near miss
  (Appendix A).
\end{enumerate}

\textbf{Limitations.} The transfer test uses one benchmark. The
unshown-table behavior seen on BIRD did not appear for Sonnet on the
BEAVER enterprise schema evaluated here (Appendix B); however, we did
not run a transfer test on a second benchmark (a Spider transfer test
was specified in advance but has not yet been run).

Sonnet ran at its API default (adaptive thinking at high effort) and
GPT-5.4 at low reasoning effort (Section 4), so the larger overstatement
for Sonnet may partly reflect reasoning budget rather than the model
alone. The prompt also told the model that all shown tables came from
one database, which was false for 81 to 100\% of retrieved prompts;
without that instruction and the database headers, Sonnet's
unshown-table rate on incomplete hybrid@5 cases fell from 49.6\% to
42.4\% in one run (Section 5.1). We test two frontier models, one prompt
format and single-turn generation; agentic systems that inspect the
schema may differ, and for them the tables an inspection tool returns
should count as shown.

GEX and GDM do not check string values or world knowledge beyond natural
keys: 3.0\% of all cases (259 of 8,575) compare a column with a string
that appears nowhere in the question or evidence, and GEX credits 148 of
them (3.7\% of its credited cases). Scrambling also shows only that an
answer depends on ID values, not where the model learned them. GEX finds
identifier keys from declared keys, integer values and column names
ending in ``id''; hand-supplied key groups can add missing foreign-key
links for integer identifiers that meet the naming rule, but scrambling
character identifiers would need a different remapping. The suffix test
could also catch a non-identifier name such as \texttt{paid} if it sat
in a declared key group. The bootstrap resamples questions, not
databases, and 21 of Sonnet's 39 key-value-dependent losses come from
one database. Unshown table names may be inferred rather than
remembered: by a looser substring match, for about 60\% of Sonnet's
queries that use an unshown table, the table's name appears in the
question or evidence, so the 96\% figure shows which tables were
missing, not that they were remembered. The transformed copy keeps
column names readable, as a real schema would, and numbers tables in
catalog order, so the tables of one database carry neighboring names; a
model could guess that an unshown table lies near the shown ones, though
not which one it is.

The audit rests on LLM judges from three families rather than on people.
Gemini 4 Neon's labels come from a chat interface, not a pinned API
checkpoint, and the API judges ran at default sampling, so no judge's
labels can be reproduced exactly. With Gemini 4 Neon left out (Sonnet,
GPT-5.4 and gpt-oss-120b cases are then decided by one judge), GEX's
gain over EX on the audit is still 10.5 points for version 1 and 10.7
for version 3, and GDM's round-2 sample stays at 35 of 38 grounded. The
fresh-case samples are small (20 to 40 cases), because few verdicts
change. On schemas built on widely known products (standard ERP tables),
a model may recall names in production too; there, such recall is a real
capability, and GEX asks a narrower question: whether a matching query
passes the implemented checks on the supplied tables, evidence and key
values.

\textbf{Conclusion.} On a public benchmark, execution match counts how
often a system's answers match, not how often they rest on what the
generator was shown. In our experiments, at unmatched reasoning
settings, this difference is largest for Sonnet, smaller for GPT-5.4,
and concentrated where retrieval is incomplete, and it distorts
estimates of retrieval effects. GEX removes much of the ungrounded
credit with mechanical checks on saved outputs and predicts execution
match on the transformed copy more closely than EX, by a wide margin for
Sonnet and a smaller one for GPT-5.4. GDM applies the same checks over a
lenient data match (which supports multiple accepted references) and
reports ungrounded credit as a separate risk. Both complement execution
match: they separate end-to-end execution success from success that
passes checks on the retrieved tables, the evidence and identifier
values.

\textbf{Use of AI tools.} Large language models are part of the method:
they generate the SQL that is scored (Section 4) and judge it in the
audit (Section 6). The core idea, the design of the study and the
metrics, and the review of every result are the authors'. An AI
assistant (Claude, Anthropic) was used to set up and run the experiments
and write their code under the authors' direction, to draft and edit
text, and, alongside LLM reviewers, to check the manuscript. Every
number was traced to a saved report or a recorded computation and every
reference checked against its source; the authors take full
responsibility for the content.

\hypertarget{references}{%
\needspace{8\baselineskip}
\section{References}\label{references}}

\begin{list}{}{\setlength{\leftmargin}{1.5em}\setlength{\itemindent}{-1.5em}\setlength{\itemsep}{1pt}\setlength{\parsep}{0pt}}
\item
  Ascoli, B. G., Kandikonda, Y. S. R., Choi, J. D. (2025). ETM: Modern
  Insights into Perspective on Text-to-SQL Evaluation in the Age of
  Large Language Models. Future Internet 17(8): 325.
\item
  BIRD-SQL Mini-Dev (2024). Released with the Soft F1 and R-VES metrics.
  \url{https://github.com/bird-bench/mini_dev}.
\item
  Chang, S., et al.~(2023). Dr.Spider: A Diagnostic Evaluation Benchmark
  towards Text-to-SQL Robustness. ICLR 2023.
\item
  Chen, P. B., Yang, D., Li, W., Wenz, F., Zhang, Y., Tatbul, N.,
  Cafarella, M., Demiralp, Ç., Stonebraker, M. (2024a). BEAVER: An
  Enterprise Benchmark for Text-to-SQL. arXiv:2409.02038 (v3, 2026).
\item
  Chen, P. B., Zhang, Y., Roth, D. (2024b). Is Table Retrieval a Solved
  Problem? Exploring Join-Aware Multi-Table Retrieval. ACL 2024.
\item
  Cormack, G. V., Clarke, C. L. A., Büttcher, S. (2009). Reciprocal Rank
  Fusion Outperforms Condorcet and Individual Rank Learning Methods.
  SIGIR 2009.
\item
  Deng, X., Awadallah, A. H., Meek, C., Polozov, O., Sun, H.,
  Richardson, M. (2021). Structure-Grounded Pretraining for Text-to-SQL.
  NAACL 2021.
\item
  Elkholy, F., Eckmann, T., Bodensohn, J.-M., Onando, M., Binnig, C.
  (2026). DoubleAgent: Towards Text-to-SQL on Enterprise Databases. VLDB
  2026 Workshop on Novel Optimizations for Visionary AI Systems (NOVAS).
\item
  Gan, Y., Chen, X., Huang, Q., Purver, M., Woodward, J. R., Xie, J.,
  Huang, P. (2021a). Towards Robustness of Text-to-SQL Models against
  Synonym Substitution. ACL 2021.
\item
  Gan, Y., Chen, X., Purver, M. (2021b). Exploring Underexplored
  Limitations of Cross-Domain Text-to-SQL Generalization. EMNLP 2021.
\item
  Hui, B., et al.~(2024). Qwen2.5-Coder Technical Report.
  arXiv:2409.12186.
\item
  Ji, X., Glenn, P., Parameswaran, A. G., Hulsebos, M. (2025). TARGET:
  Benchmarking Table Retrieval for Generative Tasks. arXiv:2505.11545.
\item
  Ji, Y., Yu, C., Shi, J., Zhou, W., Cao, X., Liang, J., Chen, H., Mao,
  Y., Yang, D., Xiao, Y. (2026). Text-to-SQL Benchmarks Toward
  Enterprise Realities: Under Massive Scopes, Complex Schemas and
  Scattered Knowledge. Findings of EMNLP 2026, 42028-42060.
\item
  Jin, T., Choi, Y., Zhu, Y., Kang, D. (2026). Pervasive Annotation
  Errors Break Text-to-SQL Benchmarks and Leaderboards. PVLDB 19(5):
  931-944.
\item
  Kim, H., et al.~(2025). FLEX: Expert-level False-Less EXecution Metric
  for Text-to-SQL Benchmark. NAACL 2025.
\item
  Kothyari, M., Dhingra, D., Sarawagi, S., Chakrabarti, S. (2023).
  CRUSH4SQL: Collective Retrieval Using Schema Hallucination For
  Text2SQL. EMNLP 2023.
\item
  Kwon, W., et al.~(2023). Efficient Memory Management for Large
  Language Model Serving with PagedAttention. SOSP 2023.
\item
  Lei, F., et al.~(2025). Spider 2.0: Evaluating Language Models on
  Real-World Enterprise Text-to-SQL Workflows. ICLR 2025.
\item
  Li, J., et al.~(2023). Can LLM Already Serve as a Database Interface?
  A BIg Bench for Large-Scale Database Grounded Text-to-SQLs. NeurIPS
  2023 Datasets and Benchmarks Track.
\item
  Luoma, K., Kumar, A. (2025). SNAILS: Schema Naming Assessments for
  Improved LLM-Based SQL Inference. Proc. ACM Manag. Data 3(1) (SIGMOD
  2025).
\item
  Luoma, K., Kumar, A. (2026). A Comparative Evaluation of Schema
  Subsetting for LLM-based NL-to-SQL over Large-Schema Databases. PVLDB
  19(9): 2019-2031.
\item
  Maamari, K., Abubaker, F., Jaroslawicz, D., Mhedhbi, A. (2024). The
  Death of Schema Linking? Text-to-SQL in the Age of Well-Reasoned
  Language Models. NeurIPS 2024 Workshop on Table Representation
  Learning.
\item
  Magar, I., Schwartz, R. (2022). Data Contamination: From Memorization
  to Exploitation. ACL 2022 (Volume 2: Short Papers), 157-165.
\item
  Nahid, M. M. H., Rafiei, D., Zhang, W., Zhang, Y. (2026). Rethinking
  Schema Linking: A Context-Aware Bidirectional Retrieval Approach for
  Text-to-SQL. Findings of EACL 2026, 4516-4546.
\item
  OpenAI (2025). gpt-oss-120b \& gpt-oss-20b Model Card.
  arXiv:2508.10925.
\item
  Panickssery, A., Bowman, S. R., Feng, S. (2024). LLM Evaluators
  Recognize and Favor Their Own Generations. NeurIPS 2024.
\item
  Pei, W., Hou, S., Li, B., Han, C., Shi, Z., Luo, Y. (2026). ROSE: An
  Intent-Centered Evaluation Metric for NL2SQL. ACL 2026, 5682-5709.
\item
  Pourreza, M., Rafiei, D. (2023). Evaluating Cross-Domain Text-to-SQL
  Models and Benchmarks. EMNLP 2023.
\item
  Ranaldi, F., et al.~(2024). Investigating the Impact of Data
  Contamination of Large Language Models in Text-to-SQL translation.
  Findings of ACL 2024, 13909-13920.
\item
  Rao, A., Gopinath, N. (2026). NIFT-SQL: Customer-Supervised Table
  Scoring for Enterprise Text-to-SQL Retrieval. arXiv:2611.12731.
\item
  Safarzadeh, M., Patel, H. L., Oroojlooy, A., Horwood, G., Roth, D.
  (2026). SPENCE: A Syntactic Probe for Detecting Contamination in
  NL2SQL Benchmarks. ACL 2026, 20222-20239.
\item
  Salemi, A., Zamani, H. (2024). Evaluating Retrieval Quality in
  Retrieval-Augmented Generation. SIGIR 2024.
\item
  Shen, C. (2026). BudgetSchemaBench: A Budget-Swept Diagnostic for
  Schema Context in Text-to-SQL. arXiv:2610.00092.
\item
  Soliman, H., Gupta, V., Roth, D., Gurevych, I. (2026). CORE-T:
  COherent REtrieval of Tables for Text-to-SQL. EMNLP 2026.
\item
  Su, D. Y., Su, S. Y., Sun, Q., Ding, Y., Liu, W. (2026). Disentangling
  Structure and Semantics: How Schema Representation Affects LLM-Based
  SQL Generation. arXiv:2608.20356.
\item
  Wretblad, N., et al.~(2024). Understanding the Effects of Noise in
  Text-to-SQL: An Examination of the BIRD-Bench Benchmark. ACL 2024.
\item
  Xiao, S., Liu, Z., Zhang, P., Muennighoff, N., Lian, D., Nie, J.-Y.
  (2024). C-Pack: Packed Resources for General Chinese Embeddings. SIGIR
  2024.
\item
  Yu, T., et al.~(2018). Spider: A Large-Scale Human-Labeled Dataset for
  Complex and Cross-Domain Semantic Parsing and Text-to-SQL Task. EMNLP
  2018.
\item
  Zhang, T., Qian, K., Sahai, S., Tian, Y., Garg, S., Sun, H., Li, Y.
  (2025a). EvoSchema: Towards Text-to-SQL Robustness Against Schema
  Evolution. PVLDB 18(10): 3655-3668.
\item
  Zhang, X., et al.~(2025b). MURRE: Multi-Hop Table Retrieval with
  Removal for Open-Domain Text-to-SQL. COLING 2025.
\item
  Zhang, Y., et al.~(2025c). Qwen3 Embedding: Advancing Text Embedding
  and Reranking Through Foundation Models. arXiv:2506.05176.
\item
  Zheng, L., et al.~(2023). Judging LLM-as-a-Judge with MT-Bench and
  Chatbot Arena. NeurIPS 2023 Datasets and Benchmarks Track.
\item
  Zhong, R., Yu, T., Klein, D. (2020). Semantic Evaluation for
  Text-to-SQL with Distilled Test Suites. EMNLP 2020.
\end{list}

\clearpage
\hypertarget{appendix}{%
\needspace{8\baselineskip}
\section{Appendix}\label{appendix}}

\hypertarget{a-how-gex-was-developed-three-versions-and-their-tests}{%
\needspace{8\baselineskip}
\subsection{A How GEX was developed: three versions and their
tests}\label{a-how-gex-was-developed-three-versions-and-their-tests}}

Versions 2 and 3 were committed with their pass criteria before they
were scored; version 1's criteria were written down with its first
results. Each pass or fail decision rested on evidence not used to write
the version's rules: the transformed copy and fresh changed cases (cases
not used in development whose verdict the new version changes). Audit
numbers for a version refined from audit cases are consistency checks
only. There were four departures from the declarations. First, version
2's fresh-case criterion also called for human labels, which were not
collected. Second, GDM's round-1 rules said that a failure on its audit
criterion meant keeping GEX rather than adopting GDM, and round 2 was
declared after that result. Third, version 2's rules (one wording error)
and GDM's rule for comparing values were amended after commit but before
any scoring. Fourth, GDM's declared headline left out questions flagged
for review; flagging proved unreliable (3 of 15 confirmed), so every
reported GDM number keeps them.

The copy itself changed twice. After the first copy run, its tables were
given globally unique names (T001 to T075). Before, each database
numbered its own tables, so a prompt mixing databases could show two
tables of the same name. The copy queries were then regenerated, and the
database-prefix rule was added to the scorer. Before this fix, version
1's Sonnet gap was \textminus{}0.2 {[}\textminus{}1.5, 0.9{]}. With version 2, the copy was
rebuilt to remap identifier keys only, matching the metric's new rule,
and the same generated queries were rerun on it. Version 1 is therefore
compared with an all-integer-keys copy, and versions 2 and 3 with the
identifier-keys copy. Metric and target changed together, so the final
transfer results are not an independent test of the development process:
version 1 gives the transfer result before any metric refinement (\textminus{}0.2
before the naming fix, \textminus{}0.8 after), and fresh changed-case audits test
the rule changes that altered verdicts (version 2's first two rules;
check 4 changes no verdict relative to version 1, whose zip scrambling
already removed the same 3 cases).

\begin{itemize}
\tightlist
\item
  \textbf{Version 1:} execution match, shown tables only, unchanged
  under scrambling of every integer key group. It passed the transfer
  test (Sonnet \textminus{}0.8 {[}\textminus{}1.9, 0.4{]}, GPT-5.4 \textminus{}1.3 {[}\textminus{}3.0, 0.5{]}). On
  incomplete top-5 retrievals it underestimated the copy (Sonnet \textminus{}2.2
  {[}\textminus{}4.4, \textminus{}0.4{]}, GPT-5.4 \textminus{}2.7 {[}\textminus{}5.1, \textminus{}0.7{]}); this was observed
  after the test and was not a declared criterion. The audit then showed
  that about a quarter of its removals were grounded answers, for two
  reasons: the evidence named the table used
  (\mbox{\texttt{colour.colour\ =\ \textquotesingle{}Black\textquotesingle{}}}),
  and scrambling changed real-world values (a correct
  \texttt{year~BETWEEN~1990~AND~2000} failed).
\item
  \textbf{Version 2:} evidence-named tables count as shown; only
  identifier keys are scrambled; any number other than 0 and 1 compared
  with any column must be given. One wording error was amended before
  any scoring. It failed one criterion (case agreement at least equal to
  version 1's): its kappa was below version 1's for both models before
  rounding (equal or 0.01 lower at two decimals), so it was not adopted.
  On 40 fresh changed cases, the two judges then in use (Claude and
  GPT-5.4) agreed on 36; they sided with its first two rules in 19 of 19
  and against its third in 16 of 16 (the remaining agreed case, under
  neither rule, also went against version 2): checking every column
  penalized ordinary values such as \textminus{}1.
\item
  \textbf{Version 3 (final):} keeps version 2's first two rules and
  narrows its third to the natural-key columns no longer scrambled
  (check 4 in Section 3). All criteria passed (Table 8). The fresh-case
  checks for versions 2 and 3 predate the three-family panel and used
  the Claude and GPT-5.4 judges only; a case counts only where both
  agree, so neither judge could decide a case alone.
\end{itemize}

\par\noindent\begin{minipage}{\linewidth}
\textbf{Table 8.} Version 3's pre-declared criteria and results, per
model. Each comparison gives version 3 first, then version 1. The two
pooled criteria follow the table.\par\medskip
\noindent\begin{tabular}{@{}
  >{\raggedright\arraybackslash}p{(\columnwidth - 4\tabcolsep) * \real{0.3333}}
  >{\raggedright\arraybackslash}p{(\columnwidth - 4\tabcolsep) * \real{0.3333}}
  >{\raggedright\arraybackslash}p{(\columnwidth - 4\tabcolsep) * \real{0.3333}}@{}}
\toprule\noalign{}
\begin{minipage}[b]{\linewidth}\raggedright
Criterion
\end{minipage} & \begin{minipage}[b]{\linewidth}\raggedright
Sonnet
\end{minipage} & \begin{minipage}[b]{\linewidth}\raggedright
GPT-5.4
\end{minipage} \\
\midrule\noalign{}
Gap within 2 points, interval covers 0 & \textminus{}0.5 {[}\textminus{}1.7, 0.6{]} & \textminus{}1.0
{[}\textminus{}2.8, 0.8{]} \\
Case agreement (kappa, each against its own copy) at least version 1's
minus 0.01 & 0.902 versus 0.902 & 0.850 versus 0.847 \\
Removed credit failing on the copy, at least version 1's minus 5 points
& 94.5\% versus 93.5\% & 92.6\% versus 87.0\% \\
\bottomrule\noalign{}
\end{tabular}
\end{minipage}\par\medskip

For the two remaining criteria, cases were pooled across all five
generators and judged where the Claude and GPT-5.4 judges, the two then
in use, agree. Audit consistency (the Section 6 sample, 107 cases;
precision within 2 points of version 1's and recall at least version
1's; a consistency check only): precision 92.4\% versus 92.2\%, recall
71.1\% versus 69.0\%. Fresh changed cases (20 drawn, all newly credited;
no newly rejected case was sampled): the two judges agreed on 18, and
sided with version 3 on all 18. The 20 cases come from only 7 distinct
questions (up to 6 cases each), so they are not independent trials, and
we report no test.

Relative to version 1, version 3 changes 52 of 8,575 verdicts. It gains
50 (36 through evidence-named tables, 14 through natural keys) and
removes 2, one each for Qwen 32B and GPT-5.4. Both removals are on
financial 108, whose reference breaks a tie by row order (Appendix D);
version 3 is scored on newly built copies, and on them the tied rows
came back in a different order. All-condition GEX rates are similar
across versions; incomplete-retrieval rates, audit recall and the share
of removed credit that fails on the copy change more (Tables 6 and 8).
GDM followed the same process (Section 7): round 1 failed one criterion,
which stays failed; a fresh sample then tested the answers GDM adds.
Version 3's criterion allowed agreement 0.01 below version 1's, a
tolerance set after version 2's near miss and before any version 3
score; at three decimals, version 3's kappa equals version 1's for
Sonnet (0.902) and exceeds it for GPT-5.4 (0.850 versus 0.847).

\hypertarget{b-enterprise-scale-beaver}{%
\needspace{8\baselineskip}
\subsection{B Enterprise scale:
BEAVER}\label{b-enterprise-scale-beaver}}

BEAVER (Chen et~al., 2024a) is an enterprise warehouse benchmark (we use
the public release's \texttt{dw} database, 97 tables in the release we
downloaded, pooled with its \texttt{nova} and \texttt{neutron} databases
into a 381-table catalog). Sonnet reads no unshown table on any of 231
questions, and the open models' rare queries that reference an unshown
table never execute, so on the enterprise schema evaluated here, EX and
the shown-tables check agree. Retrieval is harder than on BIRD (hybrid
complete@15: 58.9\% on BEAVER's synthetic questions, 43.0\% on its real
ones, compared with 94.0\% on all 1,534 BIRD dev questions). We ran Qwen
14B, Qwen 32B, gpt-oss-120b and Sonnet on BEAVER (not GPT-5.4).
Generation is the limit: on the 81 real questions whose reference
returns rows, no generator exceeds 12.3\% strict match (the same
multiset of rows, columns in reference order; stricter than the set rule
used on BIRD) even with the reference tables, join keys and business
rules; rescoring all 8,148 saved queries on MySQL 8 changes no
real-question match. On such a warehouse, measure the reference-tables
baseline first.

\hypertarget{c-audit-protocol-and-disclosures}{%
\needspace{8\baselineskip}
\subsection{C Audit protocol and
disclosures}\label{c-audit-protocol-and-disclosures}}

The rubric, both stages' prompts and the panel code will be released
with the rest of the code. Claude (at its API defaults) and GPT-5.4 (at
low reasoning effort) judged through their APIs without tools, at
default sampling. Gemini 4 Neon judged through its chat interface, using
the version served there on 1 December 2026; the authors kept the chat
transcripts. The interface does not expose a pinned checkpoint, so these
labels cannot be reproduced exactly. For the 120-case audit, Gemini 4
Neon received the stage-1 cases as a file and checked table and value
names with its own code; in stage 2 the cases were pasted as text with
an instruction not to run code. For the GDM fresh sample, both stages
ran in one conversation, and each prompt instructed Gemini 4 Neon not to
run code. Rules files, code and judge files written before 5 December
2026 call this judge ``Gemma''; the name was a mistake, and the declared
files are left unchanged. No number in the paper uses hand labels; an
informal stage-1 check of 15 cases by one author was too small to
report. Under-credit: of the 28 decided no-match audit cases, the panel
calls 7 grounded, and for 5 of those 7 it calls the reference wrong.

\hypertarget{d-reproducibility}{%
\needspace{8\baselineskip}
\subsection{D Reproducibility}\label{d-reproducibility}}

Code will be released. In the release, every number traces to a saved
report (RESULTS.md maps each number to its report), and every rules file
from GEX version 2 on was committed before that version was scored.
Rescoring without generation requires the cached model outputs, which
the release will include where licenses allow. The release will also
include a standalone scorer for GEX and GDM on SQLite databases, checked
against the experimental verdicts on the cached outputs; its ID
remapping needs replacement values within SQLite's integer range and
compatible with the table constraints (a CHECK constraint on a key
column can prevent building the copies). With key groups built from
BIRD's schema file and shown tables reconstructed from the saved
unshown-table labels, as in the experiment, its GEX verdicts agree with
the experiment's on 8,564 of 8,575 cases (99.87\%); because shown tables
are reconstructed from the experiment's labels, this check cannot catch
a table the release parser reads wrongly. The experiment's notebooks
installed sqlglot without a pinned version; the release's requirements
pin 25.20.2, under which these parity counts hold, and the scorer warns
under any other version. After these checks, the release scorer gained a
guard that skips check 3 for a reference comparing an identifier key
with an integer literal (quoted and signed forms included) or depending
on key order, resolving each column within its own SELECT scope as the
experiment's screen does; our cohort applies the same exclusions for
unquoted, unsigned literals; the experiment's screen did not treat
quoted or signed integers as literals, so the guard may differ from it
on such references. The parity counts above predate the guard, and the
parity check will be rerun with it before release. The release GEX also
does not compare results over 100,000 rows, where the experiment's EX
compared the first 100,001 rows fetched. The 11 differences come from
three questions. In the first, the reference subtracts the birth year
from the current year, while the generated queries also adjust for
whether the birthday has passed, so their agreement depends on the date
of the run. In the second (financial 108), the reference breaks a tie by
row order, a case our key-order exclusion missed. In the third (two
gpt-oss-120b cases), the original run recorded a SQLite syntax error
near the date literal
\texttt{\textquotesingle{}1994-03-03\textquotesingle{}}, so its no-match
verdict is right for the query as generated. The query text saved for
the scrambling step runs and matches, most likely because that step
stores the parser's re-rendering of the query; the scorer, reading that
saved text, therefore credits it. Checked the same way, its GDM verdicts
agree with the experiment's on 8,564 of 8,575 cases (99.87\%); the 11
differences come from the same three questions, and on every case the
scorer gives the same GDM verdict under the uniform rule as under the
experiment's conditional rule.

Data licenses: BIRD is released under CC BY-SA 4.0, so the transformed
copy, a derivative, will be released under the same license; BEAVER is
used under its access terms and is not redistributed.

\end{document}